\documentclass[journal,onecolumn]{IEEEtran}

\usepackage{amsmath,amssymb}

\usepackage{amsthm}

\usepackage{cite}
\usepackage{booktabs}
\usepackage{diagbox}
\usepackage{tikz}
\usepackage{cleveref}
\usetikzlibrary{shapes,arrows,positioning}

\usepackage{enumitem}

\makeatletter
\renewcommand{\section}{\@startsection{section}{1}{\z@}%
  {3.0ex plus 1.5ex minus 1.5ex}%
  {0.7ex plus 1ex minus 0ex}%
  {\normalfont\normalsize\centering\bfseries}}
\renewcommand{\subsection}{\@startsection{subsection}{2}{\z@}%
  {3.5ex plus 1.5ex minus 1.5ex}%
  {0.7ex plus .5ex minus 0ex}%
  {\normalfont\normalsize\bfseries}}
\makeatother

\theoremstyle{plain}
\newtheorem{theorem}{Theorem}
\newtheorem{lemma}{Lemma}
\newtheorem{corollary}{Corollary}

\theoremstyle{remark}
\newtheorem{remark}{Remark}

\newcommand{\Z}{\mathbb{Z}}

\newcommand{\calP}{\mathcal{P}}
\newcommand{\calB}{\mathcal{B}}

\title{Infinite Families of PBIBD(2)s From Array-Based QC-LDPC Codes }
\author{Hongwei Zhu,\thanks{Hongwei Zhu is with the School of Mathematics and Information Science, Guangzhou University, Guangzhou, Guangdong 510006, China. E-mail: zhwgood66@163.com; hongweizhu@gzhu.edu.cn.}
Minling Li{*},\thanks{Minling Li is with the School of Mathematics and Information Science, Guangzhou University, Guangzhou, Guangdong 510006, China. E-mail: 13425681538@139.com. *Minling Li is the corresponding author.}
Jingjie Lv, \thanks{Jingjie Lv is with the School of Electrical Engineering \& Intelligentization, Dongguan University of Technology, Dongguan 523808, China. E-mail: juxianljj@163.com.}
Quan Zhou,\thanks{Quan Zhou is with the School of Mathematics and Information Science, Guangzhou University, Guangzhou, Guangdong 510006, China. E-mail: zhouqq@gzhu.edu.cn.}
 Chunming Tang, \thanks{Chunming Tang is with the School of Mathematics and Information Science, Guangzhou University, Guangzhou, Guangdong 510006, China. E-mail: ctang@gzhu.edu.cn.}
He Zhang \thanks{He Zhang is with the School of Mathematics and Information
Science, Guangzhou University, Guangzhou, Guangdong 510006, China. E-mail: zhanghe940520@163.com.}}
\begin{document}
\maketitle
\begin{abstract}
This paper investigates a reverse problem at the interface of coding theory and combinatorial design theory: whether structured designs can be recovered from the low-weight codewords of structured low-density parity-check (LDPC) codes. We focus on a class of binary array-based quasi-cyclic LDPC (QC-LDPC) codes with parity-check matrices $H_{\mathbf{s}}(q)$, where $q$ is the circulant size and $\mathbf{s}$ specifies the exponent steps in the block rows. We prove that the supports of codewords of prescribed weights form partially balanced incomplete block designs (PBIBDs) with two associate classes, denoted by PBIBD(2)s. More precisely, for $\mathbf{s}=(0,1,2)$, the weight-six supports yield an infinite family of Latin-square-type $L_3(q)$ PBIBD(2)s; for $\mathbf{s}=(0,1)$, the weight-four and weight-six supports yield two infinite families of Latin-square-type $L_2(q)$ PBIBD(2)s; and for $\mathbf{s}=(1,4,7)$, the weight-four supports yield an infinite family of regular group-divisible PBIBD(2)s. The parameters and underlying association schemes are determined explicitly. Existing work has derived PBIBDs from quadratic-residue and rank-three invariant codes, and has used balanced incomplete block designs (BIBDs) or PBIBDs to construct QC-LDPC codes. To the best of our knowledge, this is the first systematic derivation of infinite families of PBIBD(2)s from prescribed low-weight supports of array-based QC-LDPC codes.
\end{abstract}
\section{Introduction}
The supports of fixed-weight codewords provide a natural bridge between error-correcting codes and combinatorial designs. The classical Assmus--Mattson theorem gives sufficient conditions under which these supports form $t$-designs~\cite{assmus1969}. Together with automorphism-group methods and direct counting, this viewpoint has become an important source of designs with explicitly determined parameters. The monographs of Ding~\cite{ding2018designs} and Ding and Tang~\cite{ding2022designs} give systematic accounts of the interaction between linear codes and support designs.

A substantial part of this development concerns finding $t$-designs in algebraically structured linear codes. Ding and Li constructed infinite families of $2$- and $3$-designs from linear codes~\cite{ding2017infinite}. Ding obtained infinite families of $3$-designs from a class of five-weight codes~\cite{ding2018fiveweight} and Steiner systems $S(2,4,2^m)$ from cyclic codes~\cite{ding2018steiner}. These results illustrate how explicit weight information and algebraic descriptions of supports can establish uniform subset-incidence counts. Ding and Tang subsequently constructed infinite families of near-MDS codes supporting $2$- and $3$-designs~\cite{ding2020nearMDS}, and Tang and Ding constructed an infinite family of BCH codes supporting $4$-designs~\cite{tang2021four}. Xu \emph{et al.} further obtained infinite families of $3$- and $2$-designs from almost-MDS and near-MDS codes~\cite{xu2022amds}. Wang \emph{et al.} extended the construction of infinite $3$-design families to cyclic and negacyclic codes~\cite{wang2023}. The last two contributions are especially relevant to the line of work connecting BCH, cyclic, and constacyclic code families with support designs.

The relevant theory is not confined to codes over finite fields. Preparata codes over $\mathbb Z_4$ provide infinite families of $3$-designs through their codeword supports~\cite{helleseth1999}. Fixed Lee compositions in Lee-optimal self-dual $\mathbb Z_4$-codes yield colored $t$-designs, including colored $5$-designs from $\mathbb Z_4$-Golay codes~\cite{bonnecaze2000}; moreover, an Assmus--Mattson theorem for $\mathbb Z_4$-codes has been established by means of harmonic weight enumerators~\cite{tanabe2000}. These results show that support regularity and design structure persist beyond ordinary finite-field linearity.

Other extensions of the support-design program include the theory of punctured and shortened codes, differentially uniform functions, and $t$-designs developed by Tang \emph{et al.}~\cite{tang2020functions}. Ding and Tang studied the linear codes generated by designs held in Reed--Muller and simplex codes~\cite{ding2021reed}. More recently, Ding \emph{et al.} investigated support designs of lifted projective Reed--Muller, Hamming, and simplex codes~\cite{ding2025lifted}; Ding also obtained eight new support $5$-designs from lifted linear codes~\cite{ding2024five}. Collectively, these works demonstrate the scope of the code-to-design program and motivate the search for support designs in other structured code families.

The passage from individual codewords to subcodes provides a related perspective. The support of a subcode is the union of the supports of its codewords. For a fixed dimension, the subcode support weight distribution (SSWD) counts subcodes according to the cardinality of that union. Britz and Shiromoto established sufficient conditions for fixed-weight subcode supports to form $t$-designs, including an Assmus--Mattson-type theorem and conditions on the automorphism group~\cite{britz2008}. Pan \emph{et al.} constructed optimal linear codes with few subcode support weights and determined their weight distributions and SSWDs~\cite{pan2025few}. Pan \emph{et al.} studied $t$-designs obtained from subcode supports of $r$-generalized maximum distance separable ($r$-GMDS) codes and derived formulas for their SSWDs~\cite{pan2026designs}. Pan \emph{et al.} further developed power-moment identities for SSWDs~\cite{pan2026moments}. Together with the cyclic, BCH, and near-MDS support-design constructions above, these results place the enumeration and incidence structure of code supports within a common coding-theoretic research direction.

For a binary linear code, every one-dimensional subcode contains exactly one nonzero codeword. Its SSWD therefore coincides with the nonzero part of the ordinary weight distribution. In this setting, counting supports of a fixed weight gives the number of blocks, while counting those containing a prescribed pair of coordinates determines the pair incidences. The present paper carries out both counts for selected support layers of array-based quasi-cyclic low-density parity-check (QC-LDPC) codes and identifies the association schemes governing the resulting incidences.

The distinction between full and partial balance is central to the present problem. A $t$-$(v,k,\lambda)$ design consists of $k$-element blocks on $v$ points such that every $t$-element subset is contained in exactly $\lambda$ blocks. In particular, a $2$-design with $k<v$ is a balanced incomplete block design (BIBD), with a common replication number and a single multiplicity for all pairs of distinct points. A partially balanced incomplete block design (PBIBD) retains constant block size and replication but allows the pair multiplicity to depend on an associate class in an association scheme~\cite{clatworthy1973}. In the two-class case, denoted by PBIBD(2), the two multiplicities are $\lambda_1$ and $\lambda_2$. If $\lambda_1=\lambda_2=\lambda$, the PBIBD is a BIBD with parameters $2$-$(v,k,\lambda)$. Thus partial balance provides a framework for support systems whose coordinate pairs have several structurally distinct types.

For array-based QC-LDPC codes, the circulant blocks of a parity-check matrix distinguish natural types of coordinate pairs. This raises a specific question: {\it do these algebraically defined pair types form an association scheme, and is the number of fixed-weight supports containing a pair constant within each associate class?}
An affirmative answer requires both a characterization of the support family and an exact analysis of its incidences. A weight distribution alone does not supply this information. The present work resolves these questions for four support families arising from three array-based QC-LDPC constructions.

There are important precedents for extracting PBIBDs from codes. Quadratic-residue codes and binary codes associated with rank-three groups have been used to obtain PBIBDs~\cite{shi2022}; related work on binary codes invariant under primitive rank-three groups yields PBIBDs and higher-strength designs~\cite{rodrigues2025}. Here the explicit circulant-block structure provides the point relations and the counting method. We determine the associate classes directly from block-row pairings and enumerate the supports containing each prescribed pair. The arguments require no rank-three transitivity and, for the family defined by $H_{(0,1,2)}(q)$, apply over $\mathbb Z_q$ for every odd $q$, including composite moduli.

A second motivation comes from the opposite direction of the codes--designs correspondence. LDPC codes, introduced by Gallager~\cite{gallager1962}, are defined by sparse parity-check matrices. Incidence structures offer algebraic control of sparsity and intersections. Kou \emph{et al.} developed LDPC constructions based on finite geometries~\cite{kou2001}, while Vasic and Milenkovic presented combinatorial constructions using block designs and related structures~\cite{vasic2004}. The PBIBD-to-QC-LDPC direction also has explicit antecedents: Yan and Tang constructed QC-LDPC codes from PBIBDs~\cite{yan2009}, and Donovan \emph{et al.} obtained high-rate LDPC codes from PBIBDs arising from difference covering arrays~\cite{donovan2022}. These results suggest a complementary question: \emph{can the low-weight supports of a structured LDPC code themselves be organized into a BIBD or a PBIBD?}

We answer this question affirmatively for three families of array-based QC-LDPC parity-check matrices. Array-based QC-LDPC codes are particularly suitable because their columns are indexed by two modular coordinates and their parity checks are described by a small number of affine expressions. Minimum-distance and short-cycle properties of these codes have been studied by Yang and Helleseth~\cite{yang2003} and by Milenkovic \emph{et al.}~\cite{milenkovic2006}. Here the same algebraic structure serves a different purpose: it identifies the geometry and exact incidence parameters of their low-weight support systems.

The main contributions are as follows.
\begin{enumerate}
\item For every odd $q\ge3$, the minimum-weight, weight-six supports associated with $H_{(0,1,2)}(q)$ form a PBIBD(2) on the Latin-square-type $L_3(q)$ scheme. We characterize each support by a unique bipartition and use it to obtain the two pair multiplicities $q-2$ and $2$.
\item For every integer $q\ge3$, the weight-four and weight-six supports associated with $H_{(0,1)}(q)$ give two PBIBD(2) families on the $L_2(q)$ scheme. Their coordinate-array descriptions yield explicit support counts. At $q=4$, the weight-six construction specializes to a $2$-$(16,6,12)$ design.
\item For $q\equiv3\pmod6$, $q\ge9$, the weight-four supports associated with $H_{(1,4,7)}(q)$ give regular group-divisible PBIBD(2)s. The $q^2/3$ groups are the three-element sets of a coordinate permutation, and every block meets two groups in two points each.
\item For all four support families, we determine the block count, replication number, pair multiplicities, valencies, and intersection matrices, with complete proofs valid over the stated integer ranges.
\end{enumerate}


The remainder of the paper is organized as follows. Section~II introduces the code and design terminology. Section~III states the four constructions and proves the column, support, association-scheme, and counting results needed for them. Section~IV gives numerical parameter examples, and Section~V concludes with further questions.

\section{Array-Based QC-LDPC Codes and Partially Balanced Incomplete Block Designs}
This section introduces array-based QC-LDPC codes and reviews the basic notions of association schemes and partially balanced incomplete block designs used to analyze the structures induced by low-weight codewords.
\subsection{Array-Based QC-LDPC Codes}
Low-density parity-check (LDPC) codes are binary linear codes defined by sparse parity-check matrices. Let $H$ be an $m\times n$ binary matrix. The linear code defined by $H$ is $\mathcal{C}=\left\{\mathbf{c}\in\mathbb{F}_2^n\mid H \mathbf{c}^{T}=\mathbf{0}\right\}$.
If the number of nonzero entries of $H$ is small relative to its size, then $H$ is called a low-density parity-check matrix and the corresponding code is an LDPC code. If every column of $H$ contains exactly $j$ nonzero entries and every row contains exactly $q$ nonzero entries, then $\mathcal C$ is called a $(j,q)$-regular LDPC code, where $j$ and $q$ are the column and row weights of $H$, respectively.

Array-based QC-LDPC codes are structured LDPC codes whose parity-check matrices have a special array of circulant permutation matrices~\cite{milenkovic2006}. Let $P$ be the $q\times q$ circulant permutation matrix
\[
P=
\begin{bmatrix}
0&0&0&\cdots&0&0&1\\
1&0&0&\cdots&0&0&0\\
0&1&0&\cdots&0&0&0\\
\vdots&\vdots&\vdots&\ddots&\vdots&\vdots&\vdots\\
0&0&0&\cdots&0&1&0
\end{bmatrix}.
\]
Classical array-based QC-LDPC codes are usually studied for an odd prime $q$, with parity-check matrix
\[
H_{\mathrm{arr}}=
\begin{bmatrix}
I&I&\cdots&I\\
I&P&\cdots&P^{q-1}\\
\vdots&\vdots&\ddots&\vdots\\
I&P^{j-1}&\cdots&P^{(j-1)(q-1)}
\end{bmatrix}.
\]
More generally, consider an array-based QC-LDPC code parity-check matrix of the form
\[
H=
\begin{bmatrix}
P^{a_1\cdot0}&P^{a_1\cdot1}&\cdots&P^{a_1\cdot(q-1)}\\
P^{a_2\cdot0}&P^{a_2\cdot1}&\cdots&P^{a_2\cdot(q-1)}\\
\vdots&\vdots&\ddots&\vdots\\
P^{a_j\cdot0}&P^{a_j\cdot1}&\cdots&P^{a_j\cdot(q-1)}
\end{bmatrix},
\]
where $a_1,a_2,\ldots,a_j$ are block-row exponents modulo $q$. Let $\mathbf{s}=(s_1,s_2,\ldots,s_j)\in\mathbb Z_q^j$ be the block-row step vector. We write the corresponding parity-check matrix uniformly as
\[
H_{\mathbf{s}}(q)=H_{(s_1,s_2,\ldots,s_j)}(q)=
\begin{bmatrix}
I&P^{s_1}&P^{2s_1}&\cdots&P^{(q-1)s_1}\\
I&P^{s_2}&P^{2s_2}&\cdots&P^{(q-1)s_2}\\
\vdots&\vdots&\vdots&\ddots&\vdots\\
I&P^{s_j}&P^{2s_j}&\cdots&P^{(q-1)s_j}
\end{bmatrix}.
\]
Since every row and column of a $q\times q$ circulant permutation matrix contains exactly one nonzero entry, every column of $H_{\mathbf{s}}(q)$ has weight $j$ and every row has weight $q$. Hence the corresponding code is a $(j,q)$-regular LDPC code.

Because every subblock of the array-based QC-LDPC parity-check matrix is a $q\times q$ circulant permutation matrix, each column can be divided into $j$ segments of length $q$, each being a cyclic shift of $(1,0,\ldots,0)^T$. To describe the positions of the nonzero entries, identify the $q$ unit vectors with the elements of $\mathbb Z_q$ as follows:
\[
\begin{bmatrix}
1\\0\\0\\ \vdots\\0
\end{bmatrix}
\triangleq 0,\qquad
\begin{bmatrix}
0\\1\\0\\ \vdots\\0
\end{bmatrix}
\triangleq 1,\qquad
\begin{bmatrix}
0\\0\\1\\ \vdots\\0
\end{bmatrix}
\triangleq 2,\qquad
\ldots,\qquad
\begin{bmatrix}
0\\0\\0\\ \vdots\\1
\end{bmatrix}
\triangleq q-1.
\]
Thus a unit vector is represented by the position $0,1,\ldots,q-1$ of its unique nonzero entry.

Index both the block columns of $H$ and the columns within each block by $\mathbb Z_q$. For $i,x\in\mathbb Z_q$, denote the $x$th column in block column $i$ by $C=(i,x)$. Hence all $q^2$ columns of $H$ are labeled by the point set $\mathcal P=\{(i,x)\mid i,x\in\mathbb Z_q\}=\mathbb Z_q\times\mathbb Z_q$.

For a column $C=(i,x)$, the subblock in block row $k$ and block column $i$ is $P^{s_ki}$. Therefore the nonzero position of this column in block row $k$ is
\begin{equation}
    r_k(C)=r_k(i,x)\equiv x+s_ki\pmod q,
    \label{eq:r_k(C)}
\end{equation}
where $k=1,2,\ldots,j$. Thus $C=(i,x)$ can be represented by its nonzero positions in the block rows as
\[\mathbf r(C)=\begin{bmatrix}x+s_1i&x+s_2i&\cdots&x+s_ji\end{bmatrix}^T\pmod q.
\]

Let $H_C$ denote the column of the parity-check matrix corresponding to $C\in\mathcal P$. The code is therefore
\[
\mathcal C
=
\left\{
\mathbf c=(c_C)_{C\in\mathcal P}\in\mathbb F_2^{q^2}
\;\middle|\;
H\mathbf c^T=\mathbf 0
\right\}
=
\left\{
(c_C)_{C\in\mathcal P}\in\mathbb F_2^{q^2}
\;\middle|\;
\sum_{C\in\mathcal P}c_CH_C=\mathbf 0
\right\},
\]
where the sum is taken over $\mathbb F_2$.

For a codeword $\mathbf c$, since $c_C\in\mathbb F_2$, define its support by $\operatorname{supp}(\mathbf c)=\{C\in\mathcal P\mid c_C=1\}$. Hence
\[
H\mathbf c^T=\sum_{C\in\operatorname{supp}(\mathbf c)}H_C=\mathbf0.
\]
The Hamming weight of $\mathbf c$ is $\operatorname{wt}(\mathbf c)=|\operatorname{supp}(\mathbf c)|$.
\subsection{Association Schemes}

Let $\mathcal X$ be a finite point set. Suppose that the Cartesian product $\mathcal X\times\mathcal X$ can be partitioned as
\(\mathcal{X}\times\mathcal{X}
=
R_0\cup R_1\cup\cdots\cup R_\xi,\)
where $R_0,R_1,\ldots,R_\xi$ are pairwise disjoint. Then $(\mathcal X,\{R_0,R_1,\ldots,R_\xi\})$ is a symmetric association scheme with $\xi$ associate classes if the following conditions hold:
\begin{enumerate}
    \item \(R_0=\{(C,C)\mid C\in\mathcal{X}\};\)

    \item
    For every $e=1,2,\ldots,\xi$, the relation $R_e$ is symmetric; that is, $(C,D)\in R_e$ implies $(D,C)\in R_e$.

    \item
    For any $\alpha,\beta,\gamma\in\{0,1,\ldots,\xi\}$ and any $(C_1,C_2)\in R_\alpha$, the number of points $D\in\mathcal X$ satisfying $(C_1,D)\in R_\beta$ and $(D,C_2)\in R_\gamma$ is a constant $p_{\beta\gamma}^{\alpha}$. This constant depends only on $\alpha,\beta,\gamma$ and not on the particular pair $(C_1,C_2)\in R_\alpha$.
\end{enumerate}

The constants $p_{\beta\gamma}^{\alpha}$ are called the intersection numbers. If $(C,D)\in R_e$, then $C$ and $D$ are called $e$th associates.

By the definition, for any $C\in\mathcal X$ and $e=1,2,\ldots,\xi$, the number of $e$th associates of $C$,
\(n_e
=
\left|
\{D\in\mathcal{X}\mid(C,D)\in R_e\}
\right|\)
is independent of the choice of $C$. The constant $n_e$ is called the $e$th valency. For the identity relation $R_0$, $n_0=1$. Since all $R_e$ are symmetric, $p_{\beta\gamma}^{\alpha}=p_{\gamma\beta}^{\alpha}$. When $\xi=2$, the scheme is called a symmetric association scheme with two associate classes.
\subsection{Partially Balanced Incomplete Block Designs}
An incidence structure $(\mathcal P,\mathcal B)$ is a partially balanced incomplete block design with two associate classes and parameters $(b,v,\widetilde k,r,\lambda_1,\lambda_2)$, abbreviated as a PBIBD(2), if the following conditions hold.
\begin{enumerate}[itemsep=0pt, parsep=0pt, topsep=0pt, partopsep=0pt]
    \item
    The point set $\mathcal P$ contains $v$ points and the block set $\mathcal B$ contains $b$ blocks.

    \item
    Every block $B\in\mathcal B$ contains $\widetilde k$ points.

    \item
    Every point occurs in exactly $r$ blocks.

    \item
    A symmetric association scheme $(\mathcal P,\{R_0,R_1,R_2\})$ with two associate classes can be defined on $\mathcal P$ such that, for $e=1,2$, every pair of $e$th associates occurs together in exactly $\lambda_e$ blocks.
\end{enumerate}

Counting point-block incidences in two ways gives
\[
vr=b\widetilde k,
\]
since each of the $v$ points occurs in $r$ blocks,
while each of the $b$ blocks contains $\widetilde k$ points.

If $\lambda_1=\lambda_2=\lambda$, then every pair of distinct points occurs in $\lambda$ blocks and the design reduces to a $2$-$(v,\widetilde k,\lambda)$ design. If $\lambda_1\ne\lambda_2$, it is called a proper PBIBD. According to the underlying two-class association scheme, PBIBD(2)s include the following principal types:
\begin{enumerate}[itemsep=0pt, parsep=0pt]
    \item group-divisible type;
    \item triangular type;
    \item Latin-square type;
    \item cyclic type;
    \item partial-geometric type; 
    \item other types.
\end{enumerate}
We next recall the group-divisible and Latin-square types. Further properties, parameters, and related classes can be found in~\cite{clatworthy1973}.

A PBIBD with two associate classes is group-divisible (GD) if its point set can be partitioned into $\widetilde m$ disjoint groups $\mathcal P=G_1\cup\cdots\cup G_{\widetilde m}$, $|G_e|=n$, such that two distinct points in the same group are first associates and points in different groups are second associates. The corresponding association scheme is group-divisible. In this case, $v=\widetilde mn$, $n_1=n-1$, and $n_2=n(\widetilde m-1)$. Its intersection matrices $P_1=(p_{\alpha\beta}^{1})_{\alpha,\beta=1,2}$ and $P_2=(p_{\alpha\beta}^{2})_{\alpha,\beta=1,2}$ are
\[
P_1=(p_{\alpha\beta}^{\,1})
=
\begin{pmatrix}
n-2 & 0\\
0 & n(\widetilde m-1)
\end{pmatrix},
P_2=(p_{\alpha\beta}^{\,2})
=
\begin{pmatrix}
0 & n-1\\
n-1 & n(\widetilde m-2)
\end{pmatrix}.
\]

For a PBIBD with two associate classes, the condition $p_{12}^{1}=0$ or $p_{12}^{2}=0$ is necessary and sufficient for the scheme to be group-divisible. If $p_{12}^{2}=0$, the two associate classes, together with $\lambda_1,\lambda_2$ and $n_1,n_2$, may be interchanged, so we may assume $p_{12}^{1}=0$.

According to the relations among $r,\lambda_1$, and $\lambda_2$, group-divisible PBIBDs are classified as follows:
\begin{enumerate}[itemsep=0pt, parsep=0pt]
    \item if $r-\lambda_1=0$, the design is singular group-divisible (SGD);
    \item if $r-\lambda_1>0$ and $rk-v\lambda_2=0$, it is semiregular group-divisible (SRGD);
    \item if $r-\lambda_1>0$ and $rk-v\lambda_2>0$, it is regular group-divisible (RGD).
\end{enumerate}

Let an association scheme with two classes have $v=n^2$ points arranged in an $n\times n$ array, on which $i-2$ mutually orthogonal Latin squares are superimposed. For any point $\alpha\in\mathcal P$, points in the same row, the same column, or carrying the same symbol in one of the Latin squares are declared first associates of $\alpha$; all remaining points are second associates. This is the Latin-square-type $L_i(n)$ association scheme. A PBIBD(2) based on this scheme is an $L_i(n)$-type PBIBD(2). Its valencies are $n_1=i(n-1)$ and $n_2=(n-1)(n-i+1)$, and its intersection matrices are
\[
P_1=
\begin{pmatrix}
i^2-3i+n & (i-1)(n-i+1)\\
(i-1)(n-i+1) & (n-i)(n-i+1)
\end{pmatrix},
P_2=
\begin{pmatrix}
i(i-1) & i(n-i)\\
i(n-i) & (n-i)^2+i-2
\end{pmatrix}.
\]
\section{PBIBDs From Array-Based QC-LDPC Codes}
This section constructs partially balanced incomplete block designs from supports of prescribed-weight codewords in array-based QC-LDPC codes. We analyze the column structure of the parity-check matrix and the pairing relations among columns in a support, determine the association relations on the point set, and then derive the PBIBD parameters and association-scheme types.

The point set $\mathcal P$ consists of all columns of $H$. Accordingly, we refer to points of $\mathcal P$ as columns and call an ordered pair $(C_1,C_2)$ of distinct columns a column pair.

We first define the block-row pairing relation between columns. If, in block row $k\in\{1,\dots,j\}$,
\[
    r_k(C_1)\equiv r_k(C_2)\pmod q,
\]
then $C_1$ and $C_2$ are said to be paired in block row $k$, and $(C_1,C_2)$ is a paired column pair. Otherwise they are unpaired in block row $k$.

The following theorems are the main results. They show how supports of prescribed-weight codewords in array-based QC-LDPC codes yield PBIBD(2)s.

\begin{theorem}
\label{thm:pbiBD_structure1}
Let $q\ge3$ be odd, take $\mathbf s=(0,1,2)$, and consider the three-block-row parity-check matrix
\[
H_{\mathbf{s}}(q)=H_{(0,1,2)}(q)=
\begin{bmatrix}
I&I&I&\cdots&I\\
I&P&P^2&\cdots&P^{q-1}\\
I&P^2&P^4&\cdots&P^{2(q-1)}
\end{bmatrix}.
\]
Let $\calP$ be the set of all columns of $H_{(0,1,2)}(q)$ and let $\calB$ be the family of supports of all weight-six codewords in the code defined by $H_{(0,1,2)}(q)$, whose minimum distance is six. Then $(\calP,\calB)$ is a PBIBD(2) based on the Latin-square-type $L_3(q)$ association scheme, with parameters
\[
\left(\frac{q^2(q-1)(q-2)}{6},q^2,6,(q-1)(q-2),q-2,2\right).
\]
\end{theorem}

\begin{theorem}
\label{thm:pbiBD_structure2}
Let $q\ge3$, take $\mathbf s=(0,1)$, and consider the two-block-row parity-check matrix
\[
H_{\mathbf{s}}(q)=H_{(0,1)}(q)=
\begin{bmatrix}
I & I & I & \cdots & I\\
I & P^{1} & P^{2} & \cdots & P^{q-1}
\end{bmatrix}.
\]
Let $\calP$ be the set of all columns of $H_{(0,1)}(q)$ and let $\calB$ be the family of supports of all weight-four codewords in the code defined by $H_{(0,1)}(q)$, whose minimum distance is four. Then $(\calP,\calB)$ is a PBIBD(2) based on the Latin-square-type $L_2(q)$ association scheme, with parameters $$\left(\frac{q^2(q-1)^2}{4},q^2,4,(q-1)^2,q-1,1\right).$$
\end{theorem}

\begin{theorem}
\label{thm:pbiBD_structure3}
Let $q\ge3$, take $\mathbf s=(0,1)$, and again consider the two-block-row parity-check matrix
\[
H_{\mathbf{s}}(q)=H_{(0,1)}(q)=
\begin{bmatrix}
I & I & I & \cdots & I\\
I & P^{1} & P^{2} & \cdots & P^{q-1}
\end{bmatrix}.
\]
Let $\calP$ be the set of all columns of $H_{(0,1)}(q)$ and let $\calB$ be the family of supports of all weight-six codewords in the same code. Then $(\calP,\calB)$ is a PBIBD(2) based on the Latin-square-type $L_2(q)$ association scheme, with parameters
\[
\left(\frac{q^2(q-1)^2(q-2)^2}{6},q^2,6,(q-1)^2(q-2)^2,(q-1)(q-2)^2,3(q-2)^2\right).
\]
In particular, it is a proper two-class PBIBD when $q\ne4$. For $q=4$, $\lambda_1=\lambda_2=12$, so it reduces to a $2$-$(16,6,12)$ design.
\end{theorem}

\begin{theorem}
\label{thm:weight4_pbibd_q3mod6}
Let $q\equiv3\pmod6$ with $q\ge9$, take $\mathbf s=(1,4,7)$, and consider the three-block-row parity-check matrix
\[
H_{\mathbf{s}}(q)=H_{(1,4,7)}(q)=
\begin{bmatrix}
I & P^{1} & P^{2} & \cdots & P^{q-1}\\
I & P^{4} & P^{8} & \cdots & P^{4(q-1)}\\
I & P^{7} & P^{14} & \cdots & P^{7(q-1)}
\end{bmatrix}.
\]
Let $\mathcal P$ be the set of all columns of $H_{(1,4,7)}(q)$ and let $\mathcal B$ be the family of supports of all weight-four codewords in the code defined by this matrix, whose minimum distance is two. Then $(\mathcal P,\mathcal B)$ is a regular group-divisible PBIBD(2) with parameters
\[
\left(\frac{q^2(q^2-3)}2,q^2,4,2(q^2-3),q^2-3,4\right).
\]
\end{theorem}

\begin{remark}
Within the range covered by Clatworthy's tables of two-associate-class PBIBDs, some small instances have the same parameters as known designs~\cite{clatworthy1973}. For example, for $q=3$, the design from the weight-four supports of $H_{(0,1)}(3)$ has the same parameters as LS26 after interchanging the two associate classes. The contribution here is the unified derivation of the $L_2(q)$, $L_3(q)$, and group-divisible PBIBD(2) families from prescribed-weight supports of array-based QC-LDPC codes, together with parameter families varying with $q$.
\end{remark}

To prove the theorems, we first establish basic lemmas on column structure and block-row pairings. These lemmas determine the association relations on $\mathcal P$ and support the subsequent parameter calculations.

We first consider pairings in $H_{(0,1,2)}(q)$ and $H_{(0,1)}(q)$. In proving that the Tanner graph of $\mathcal C(q,j)$ has no $4$-cycles, Yang and Helleseth~\cite[Proposition~1]{yang2003} observed that two distinct columns sharing nonzero positions in two rows must coincide. In our terminology, two distinct columns cannot be paired in two different block rows. Their statement assumes prime $q$ and does not give the congruence argument needed here. We therefore isolate and prove the property for every odd $q\ge3$.

\begin{lemma}
\label{lemma:edge_disjoint1}
Let $q\ge3$ be odd. In $H_{(0,1,2)}(q)$, any two distinct columns are paired in at most one block row.
\end{lemma}

\begin{IEEEproof}
Suppose distinct columns $C_1=(i_1,x_1)$ and $C_2=(i_2,x_2)$ are paired in block rows $\alpha$ and $\beta$, where $\alpha\ne\beta$. Then $x_1+s_\alpha i_1\equiv x_2+s_\alpha i_2\pmod q$ and $x_1+s_\beta i_1\equiv x_2+s_\beta i_2\pmod q$. Subtraction gives $(s_\alpha-s_\beta)(i_1-i_2)\equiv0\pmod q$. Since $|s_\alpha-s_\beta|\in\{1,2\}$ and $q$ is odd, this difference is invertible modulo $q$. Hence $i_1\equiv i_2$ and then $x_1\equiv x_2$, so $C_1=C_2$, a contradiction.
\end{IEEEproof}

\begin{lemma}
\label{lemma:edge_disjoint2}
Let $q\ge3$. In $H_{(0,1)}(q)$, any two distinct columns are paired in at most one block row.
\end{lemma}

\begin{IEEEproof}
If distinct $C_1=(i_1,x_1)$ and $C_2=(i_2,x_2)$ were paired in both block rows, subtraction of the two pairing congruences would give $(s_\alpha-s_\beta)(i_1-i_2)\equiv0\pmod q$. Here $|s_\alpha-s_\beta|=1$, so $i_1\equiv i_2$ and then $x_1\equiv x_2$. Thus $C_1=C_2$, a contradiction.
\end{IEEEproof}

We next consider $H_{(1,4,7)}(q)$. Unlike the preceding matrices, it contains triples of distinct columns having the same nonzero positions in every block row. For $q\equiv3\pmod6$, write $q=3m'$ and define
\[
\rho:\mathcal P\longrightarrow\mathcal P,\qquad
\rho(i,x)\equiv (i+m',x-m')\pmod{3m'}.
\]
We call $\rho$ the $\rho$-pairing map. Moreover, $\rho^2(i,x)\equiv(i+2m',x-2m')\pmod{3m'}$ and $\rho^3(i,x)=(i,x)$. Hence $\rho$ is a bijection of $\mathcal P$ with $\rho^{-1}=\rho^2$.

\begin{lemma}
\label{lemma:same_site_of_3column}
Let $q\equiv3\pmod6$. For $H_{(1,4,7)}(q)$, every column $C=(i,x)$ is paired with $\rho(C)$ and $\rho^2(C)$ in all three block rows, and these three columns are pairwise distinct.
\end{lemma}

\begin{IEEEproof}
Write $q=3m'$, where $m'$ is odd. For $C_1=(i,x)$ and $k\in\{1,2,3\}$,
$r_k(\rho(C_1))\equiv(x-m')+s_k(i+m')\equiv x+s_ki+(s_k-1)m'\pmod{3m'}$.
Since $s_k\equiv1\pmod3$, $(s_k-1)m'\equiv0\pmod{3m'}$. Thus $r_k(\rho(C_1))\equiv r_k(C_1)$ in all three block rows, So the column vectors corresponding to $\rho(C_1)$ and $C_1$ are completely the same.

The same argument shows that $C_1,\rho(C_1)$, and $\rho^2(C_1)$ have identical column vectors.

If $\rho(i,x)=(i,x)$, then $m'\equiv0\pmod{3m'}$, which is impossible for $m'\ge1$. The same argument separates $\rho^2(i,x)$ from the other two columns.
\end{IEEEproof}

The next lemma shows that these $\rho$-orbits exhaust all pairs of distinct columns paired in all three block rows.

\begin{lemma}
Let $q\equiv3\pmod6$. If two columns $(i_1,x_1)$ and $(i_2,x_2)$ of $H_{(1,4,7)}(q)$ are paired in all three block rows, then $(i_1,x_1)$ equals $(i_2,x_2)$, $\rho(i_2,x_2)$, or $\rho^2(i_2,x_2)$ modulo $3m'$.
\label{lemma:three_case_of_equal_cloumn}
\end{lemma}

\begin{IEEEproof}
Pairing in every block row gives $x_1+s_ki_1\equiv x_2+s_ki_2\pmod{3m'}$. Taking $s_k=1,4$ gives
\[
\begin{cases}
    x_1+i_1\equiv x_2+i_2\pmod{3m'}\\
    x_1+4i_1\equiv x_2+4i_2\pmod{3m'}\\
\end{cases}
\]
Subtracting yields $3i_1\equiv3i_2\pmod{3m'}$, hence $i_1\equiv i_2\pmod{m'}$. Thus, modulo $3m'$, $i_1$ equals $i_2$, $i_2+m'$, or $i_2+2m'$.

In the first case the first congruence gives $x_1\equiv x_2$, hence the columns coincide.In the second case, $x_1\equiv x_2-m'$, so $(i_1,x_1) \equiv \rho(i_2,x_2)$.In the third case, $x_1\equiv x_2-2m'$, so $(i_1,x_1) \equiv \rho^2(i_2,x_2)$.
\end{IEEEproof}

\begin{remark}
By Lemma~\ref{lemma:three_case_of_equal_cloumn} and the bijectivity of $\rho$, the maps $\rho$ and $\rho^2$ partition $\mathcal P$ into $q^2/3$ disjoint triples $\{C,\rho(C),\rho^2(C)\}$. Call each triple a $\rho$-paired column set and denote them by $G_a'$, $1\le a\le q^2/3$. The three columns within a $G_a'$ have identical matrix columns, whereas different $G_a'$ correspond to different column vectors.
\end{remark}

We next count the columns paired with a fixed column; these counts give the valencies of the two associate classes.

\begin{lemma}
\label{lemma:column_intersection1}
Let $q\ge3$ be odd. For $H_{(0,1,2)}(q)$, exactly $3(q-1)$ distinct columns are paired with a fixed column $(i,x)$, and the three block-row solution sets have no common column other than $(i,x)$.
\end{lemma}

\begin{IEEEproof}
For fixed $k$, the equation
\begin{equation}
x + s_k i \equiv x' + s_k i' \pmod{q}
\label{eq:intersection_condition}
\end{equation}
determines a unique $x'\equiv x+s_k(i-i')$ for every $i'\in\Z_q$, and hence has $q$ solutions. Excluding $(i,x)$ leaves $q-1$ distinct columns paired with it in block row $k$.
If $(i',x')$ satisfies the equations \eqref{eq:intersection_condition} for two different block rows, Lemma~\ref{lemma:edge_disjoint1} gives $(i',x')=(i,x)$. Thus the three solution sets are disjoint after the original column is removed, giving $3(q-1)$ paired columns.
\end{IEEEproof}

\begin{lemma}
\label{lemma:column_intersection2}
Let $q\ge3$. For $H_{(0,1)}(q)$, exactly $2(q-1)$ distinct columns are paired with a fixed column $(i,x)$, and the two block-row solution sets have no common column other than $(i,x)$.
\end{lemma}

\begin{IEEEproof}
As in the proof of the lemma \ref{lemma:column_intersection1}, for each $i'\in\Z_q$ there is a unique $x'\equiv x+s_k(i-i')$, so Excluding $(i,x)$ leaves $q-1$ distinct columns paired with it in block row $k$.
Lemma~\ref{lemma:edge_disjoint2} shows that only $(i,x)$ can occur in both solution sets. Therefore, there are $2(q-1)$ distinct columns paired with $(i,x)$ in total.
\end{IEEEproof}

We next determine the minimum distances needed to identify the relevant support layers. For prime $q$, Yang and Helleseth~\cite{yang2003} obtained minimum distance four for the two-row array-based QC-LDPC code and, for $q\ge5$, minimum distance six for the three-row array-based QC-LDPC code. Since our constructions also use composite moduli, we supply direct proofs under the stated hypotheses.

\begin{lemma}\label{lemma:min_distance1}
Let $q\ge3$ be odd. The code with parity-check matrix $H_{(0,1,2)}(q)$ has minimum distance six.
\end{lemma}
\begin{IEEEproof}
Each column contributes one $1$ to each block row. The parity-check condition $H\mathbf c^T=\mathbf0$ therefore implies that every codeword has even weight. We exclude weights two and four and then construct a weight-six codeword.

Two distinct columns are paired in at most one block row by Lemma~\ref{lemma:edge_disjoint1}. In either remaining block row they occupy two distinct positions, and the multiplicities of these two positions are both odd. Thus a weight-two support cannot satisfy the parity-check condition.

For a putative weight-four support, the multiplicities in any block row must be $(2,2,0,\ldots,0)$ or $(4,0,\ldots,0)$. In the latter case every pair of its columns is paired in that block row. Lemma~\ref{lemma:edge_disjoint1} then forces four distinct positions in any other block row, contradicting even parity. Consequently all three block rows must have multiplicity pattern $(2,2)$.

Choose one of the four columns, $C_0=(i_0,x_0)$, and label the others $C_1,C_2,C_3$ so that they are paired with $C_0$ in block rows $1,2,3$, respectively. This gives, modulo $q$,
\[
\begin{cases}
    x_0\equiv x_1\\
    x_0+i_0\equiv x_2+i_2\\
    x_0+2i_0\equiv x_3+2i_3.
\end{cases}
\]

The remaining pairs in those rows are $(C_2,C_3)$, $(C_1,C_3)$, and $(C_1,C_2)$, so 
\[
\begin{cases}
    x_2\equiv x_3\\
    x_1+i_1\equiv x_3+i_3\\
    x_1+2i_1\equiv x_2+2i_2.
\end{cases}
\]
Subtracting the corresponding equations yields 
\[
\begin{cases}
    i_0-i_1\equiv i_2-i_3\\
    2(i_0-i_1)\equiv2(i_3-i_2).
\end{cases}
\]
Therefore $4(i_0-i_1)\equiv0\pmod q$. Since $q$ is odd, $\gcd(4,q)=1$, and hence $i_0=i_1$ in $\mathbb Z_q$. Together with $x_0=x_1$, this contradicts the distinctness of the columns. Thus $d\ge6$.

Choose three distinct elements $h_1,h_2,h_3\in\mathbb Z_q$ and put $a_u=-2h_u$. The $a_u$ are also distinct because $2$ is invertible modulo $q$. Define $C_{uw}=(h_w-a_u,a_u), u,w\in\{1,2,3\}.$

By the equction \eqref{eq:r_k(C)}, their row positions are $r_1(C_{uw})\equiv a_u$, $r_2(C_{uw})\equiv h_w$, and $r_3(C_{uw})\equiv 2h_w-a_u \pmod{q}$. Delete the diagonal columns and set $S_1=\{C_{uw}:u,w\in\{1,2,3\},\ u\ne w\}$.
If $C_{uw}=C_{u'w'}$, equality of the second coordinates gives $a_u=a_{u'}$, hence $u=u'$. Equality of the first coordinates then gives $h_w=h_{w'}$, hence $w=w'$. Thus $|S_1|=6$.

In block row 1 each $a_u$ occurs twice, and in block row 2 each $h_w$ occurs twice. In block row 3,
\[
r_3(C_{uw})\equiv 2(h_u+h_w)\equiv r_3(C_{wu})\pmod q.
\]
Thus the six columns can be paired in block row 3 as well. Every occupied row position has even multiplicity, so the indicator vector $\mathbf c_{S_1}$ satisfies the parity-check condition. It has weight six, giving $d\le6$ and completing the proof.
\end{IEEEproof}

\begin{lemma}\label{lemma:min_distance2}
For $q\ge3$, the code defined by $H_{(0,1)}(q)$ has minimum distance four and contains codewords of weight six.
\end{lemma}
\begin{IEEEproof}
By the parity-check condition $H\mathbf c^T=\mathbf0$, all codewords have even weight. A weight-two support would consist of distinct columns $C_1,C_2$. By Lemma~\ref{lemma:edge_disjoint2}, at least one block row has different row positions for these two columns. Both positions then have odd multiplicity, contradicting the parity-check condition. Hence $d\ge4$.

Choose $\alpha_1\ne\alpha_2$ and $\beta_1\ne\beta_2$ in $\mathbb Z_q$ and define $C_{uw}=(\beta_w-\alpha_u,\alpha_u), u,w\in\{1,2\}.$
By the equction \eqref{eq:r_k(C)},  their row positions are $r_1(C_{uw})\equiv \alpha_u$ and $r_2(C_{uw})\equiv \beta_w \pmod{q}$. Then the four columns are distinct. Each $\alpha_u$ occurs twice in block row 1 and each $\beta_w$ occurs twice in block row 2, so they satisfy the parity-check condition. This produces a weight-four codeword and proves $d=4$.

For weight six, choose three distinct $a_1,a_2,a_3$ and three distinct $h_1,h_2,h_3$ in $\mathbb Z_q$. Let $C_{uw}'=(h_w-a_u,a_u)$ for $u,w\in\{1,2,3\}$, and remove $C_{11}',C_{22}',C_{33}'$. The resulting set $S_1=\{C_{uw}':u,w\in\{1,2,3\},\ u\ne w\}$
contains six distinct columns. By the equction \eqref{eq:r_k(C)},  their row positions are $r_1(C_{uw})\equiv a_u$ and $r_2(C_{uw})\equiv h_w \pmod{q}$. Each $a_u$ occurs twice in the  block row 1 and each $h_w$ occurs twice in the  block row 2. Hence $\mathbf c_{S_1}$ satisfies the parity-check condition and has weight six.
\end{IEEEproof}

\begin{corollary}\label{cor:min_distance_rho}
If $q\equiv3\pmod6$, the code defined by $H_{(1,4,7)}(q)$ has minimum distance two.
\end{corollary}
\begin{IEEEproof}
Lemma~\ref{lemma:same_site_of_3column} gives three distinct coordinates $C,\rho(C),\rho^2(C)$ with identical matrix columns. Any two therefore support a weight-two codeword. There is no weight-one codeword because the parity-check matrix has no zero column. Hence $d=2$.
\end{IEEEproof}

We now examine the pairing patterns within the support layers. For prime $q\ge5$, the normal form for weight-six codewords in~\cite[Theorem~4]{yang2003} exhibits three disjoint pairs in each block row. The following proof extends this property to every odd $q\ge3$ without assuming a field.

\begin{lemma}\label{lemma:matching_structure1}
Let $q\ge3$ be odd and let $S$ be a weight-six support for $H_{(0,1,2)}(q)$. In each block row its six columns form exactly three disjoint column pairs. Equivalently, the row-position multiplicities are $(2,2,2,0,\ldots,0)$.
\end{lemma}
\begin{IEEEproof}
The parity-check condition requires even multiplicity at each row position. Since a block row receives six $1$s, its only possible multiplicity patterns are $(2,2,2)$, $(4,2)$, and $(6)$, with zeros suppressed.

If all six columns occupy the same row position in one block row, every pair is paired there. By Lemma~\ref{lemma:edge_disjoint1}, in any other block row they must occupy six distinct positions, contradicting even parity.

If the pattern is $(4,2)$, let $C_1,C_2,C_3,C_4$ occupy the same row position in one block row. In another block row these four columns occupy four distinct row positions. To satisfy even parity, each of these four row positions must occur at least once more, but the remaining two columns can fill at most two of these row positions. At least two positions retain odd multiplicity, again a contradiction. Therefore the pattern must be $(2,2,2)$ in every block row.
\end{IEEEproof}

\begin{lemma}\label{lemma:matching_structure}
Let $q\ge3$ and let $S$ be a support for $H_{(0,1)}(q)$. If $|S|=4$, each block row consists of two disjoint column pairs, with multiplicity pattern $(2,2,0,\ldots,0)$. If $|S|=6$, each block row consists of three disjoint column pairs, with pattern $(2,2,2,0,\ldots,0)$.
\end{lemma}
\begin{IEEEproof}
Each occupied row position has even multiplicity because $H\mathbf c^T=\mathbf0$. 

When $|S|=4$, the possible patterns are $(2,2)$ and $(4)$. The latter would make the four columns pairwise paired in one block row. By Lemma~\ref{lemma:edge_disjoint2}, they would occupy four different row positions in the other block row, contradicting parity. This proves that the latter pattern is impossible. Hence only $(2,2)$ remains.

When $|S|=6$, the possible patterns are $(2,2,2)$, $(4,2)$, and $(6)$. In pattern $(6)$, the six columns are pairwise paired in one block row. By Lemma~\ref{lemma:edge_disjoint2}, they occupy six distinct positions in the other block row, which contradicts even parity. This proves that the latter pattern is impossible.

For pattern $(4,2)$, partition the support into sets $S_1=\{C_1,C_2,C_3,C_4\}$ and $S_2=\{C_5,C_6\}$ occupying the two positions. In the other block row, no two columns from $S_1$ can be paired, nor can the two columns from $S_2$. Thus any repeated position contains at most one column from each set, and its multiplicity is at most two. Even parity would therefore require three cross-pairs, each containing a column of $S_2$. This is impossible because $|S_2|=2$. Hence only $(2,2,2)$ remains.
\end{IEEEproof}

By Corollary~\ref{cor:min_distance_rho}, the minimum-weight supports for $H_{(1,4,7)}(q)$ are pairs from a common $\rho$-orbit. The next lemma identifies the complete weight-four support layer, which will underlie the group-divisible construction.

\begin{lemma}\label{lemma:two_rho_set_matching}
Let $q\equiv3\pmod6$, $q\ge3$, and $S\subseteq\mathcal P$ with $|S|=4$. Then $S$ supports a codeword for $H_{(1,4,7)}(q)$ if and only if there are two different $\rho$-paired column sets $G_a',G_e'$ and two-element subsets $G_a''\subseteq G_a'$, $G_e''\subseteq G_e'$ such that
\[
S=G_a''\cup G_e'',\qquad 1\le a<e\le q^2/3.
\]
\end{lemma}
\begin{IEEEproof}
Write $q=3m'$ with $m'$ odd. For sufficiency, choose distinct $G_a',G_e'$ and two-element subsets $G_a''=\{C_1,C_2\}$ and $G_e''=\{C_3,C_4\}$. By Lemma~\ref{lemma:same_site_of_3column}, $C_1,C_2$ have the same row position in every block row, as do $C_3,C_4$. Hence all occupied row positions have even multiplicity. The two $\rho$-paired column sets are disjoint, so their chosen subsets have union of size four and give a codeword support.

For necessity, take any weight-four support $S$. Let $\alpha,\beta,\gamma$ be the numbers of $\rho$-paired column sets from which $S$ selects one, two, and three columns, respectively. Then $\alpha+2\beta+3\gamma=4$, giving the possibilities
\[
(\alpha,\beta,\gamma)\in\{(4,0,0),(2,1,0),(1,0,1),(0,2,0)\}.
\]
The last possibility has already been shown to work. We exclude the others.

For $(1,0,1)$, the three columns from one $\rho$-paired column set have identical column vectors, whose binary sum equals that same vector. The remaining column must therefore have the same vector. By Lemma~\ref{lemma:three_case_of_equal_cloumn}, it belongs to the same $\rho$-paired column set, contradicting that an $\rho$-paired column set has only three coordinates.

For $(2,1,0)$, the two columns from the same $\rho$-paired column set cancel. TThe remaining two columns must be paired in all three block rows; Lemma~\ref{lemma:three_case_of_equal_cloumn} then places them in a same $\rho$-paired column set, contrary to this case assumption.

It remains to exclude $(4,0,0)$. Parameterize the $\rho$-paired column set containing $(i,x)$ by $u=x+i\pmod{3m'}, w=i\pmod{m'},$
where $u\in\mathbb Z_{3m'}$ and $w\in\mathbb Z_{m'}$. Both labels are unchanged under $\rho(i,x)=(i+m',x-m')$ and under $\rho^2$. Conversely, equal $\rho$-paired column set labels imply $i_2\equiv i_1\pmod{m'}$, so $i_2-i_1$ is $0,m'$, or $2m'$ modulo $3m'$. Substitution in $x_2+i_2\equiv x_1+i_1\pmod{3m'}$ gives, respectively, $x_2=x_1$, $x_2=x_1-m'$, or $x_2=x_1-2m'$. Thus the coordinates coincide or differ by $\rho$ or $\rho^2$. The labels $(u,w)$ are therefore well-defined and uniquely identify an $\rho$-paired column set. Its three row positions are $u,u+3w,u+6w$ modulo $3m'$.

Let the four distinct $\rho$-paired column sets be $(u_\delta,w_\delta)$, $1\le \delta\le4$, with one column chosen from each, denoted by $C_1,C_2,C_3,C_4$. In block row 1, parity requires either all $u_\delta$ to be equal or two equal pairs. If all equal $u$, the second block row has row positions $u+3w_\delta$. Even parity forces two of these to coincide, implying $w_\delta=w_{\delta'}$ modulo $m'$ and hence identical   $\rho$-paired column set labels, a contradiction.

Next, we prove that the four columns are pairwise equal in pairs. Relabel so that in block row 1, $u_1=u_2=a \in \mathbb Z_q$, $u_3=u_4=e \in \mathbb Z_q$, with $a\ne e$. Put $A=\{w_1,w_2\}$ and $E=\{w_3,w_4\}$. Within either set, two columns cannot occupy the same row position in block row 2, since that would give identical $\rho$-paired column set labels. The same holds in block row 3 because $2$ is invertible modulo $m'$. In the remaining two block rows, the pairings of columns must cross between $A$ and $E$.

Relabel within $E$ so that block row 2 pairs $C_1$ with $C_3$ and $C_2$ with $C_4$. Then $e-a\equiv3(w_1-w_3)\equiv3(w_2-w_4)\pmod{3m'}.$
Write $e-a\equiv3h\pmod{3m'}$ for the unique $h\in\mathbb Z_{m'}$. This gives
\begin{equation}
    \begin{cases}
    h\equiv w_1-w_3 \pmod{m'}\\
    h\equiv w_2-w_4 \pmod{m'}
    \end{cases}
\label{eq:h_11}
\end{equation}
There are two possible cross-pairings in block row 3. If the same pairing as in block row 2 is used in block row 3, $e-a\equiv6(w_1-w_3)\pmod{3m'}$, giving
$h\equiv2(w_1-w_3)\pmod{m'}$. Substituting this congruence into the first congruence of the system \eqref{eq:h_11} gives $w_1-w_3\equiv0$ and $h\equiv0\pmod{m'}$. Consequently $e=a$, a contradiction.

For the other pairing, $C_1$ and $C_4$ are paired, as are $C_2$ and $C_3$. Hence $e-a\equiv6(w_1-w_4)\equiv6(w_2-w_3)\pmod{3m'},$
and therefore
\begin{equation}
    \begin{cases}
        h \equiv 2(w_1-w_4) \pmod{m'}\\
        h \equiv 2(w_2-w_3) \pmod{m'}
    \end{cases}
    \label{eq:h_2_w_1}
\end{equation}
Combining the first congruence of the system \eqref{eq:h_2_w_1} with that of the system \eqref{eq:h_11} gives $h\equiv2(w_4-w_3)\pmod{m'}$, whereas combining the second congruence of the system \eqref{eq:h_2_w_1} with that of the system \eqref{eq:h_11} gives $h\equiv2(w_3-w_4)\pmod{m'}$.
Adding these yields $2h\equiv0\pmod{m'}$. Since $m'$ is odd, $h\equiv0$, again forcing $a=e$. This excludes $(4,0,0)$.

Only $(0,2,0)$ remains: the support consists of two columns from each of two distinct $\rho$-paired column sets, as claimed.
\end{IEEEproof}

The preceding results characterize individual supports. We next consider all coordinates simultaneously and show that their pairing relations define two-class association schemes. This separates the underlying geometry of the point set from the choice of support weight.

\begin{lemma}\label{lemma:relation_partition}
Suppose that the parity-check matrix has $j$ block rows.
Define three binary relations on the point set $\mathcal P$ by
\begin{align*}
R_0&=\{(C,C):C\in\mathcal P\},\\
R_1&=\{(C,D)\in\mathcal P\times\mathcal P:
C\ne D,\ r_k(C)\equiv r_k(D)\pmod q
\text{ for some }k\in\{1,\dots,j\}\},\\
R_2&=\{(C,D)\in\mathcal P\times\mathcal P:
C\ne D,\ r_k(C)\not\equiv r_k(D)\pmod q
\text{ for every }k\in\{1,\dots,j\}\}.
\end{align*}
Then $R_0,R_1,R_2$ are pairwise disjoint, have union
$\mathcal P\times\mathcal P$, and are all symmetric.
Thus, $R_1$ and $R_2$ classify all unordered pairs of
distinct columns into two categories.
\end{lemma}
\begin{IEEEproof}
Let $C_1,C_2\in\mathcal P$ be distinct columns.
Either there exists $k\in\{1,\dots,j\}$ such that
$r_k(C_1)\equiv r_k(C_2)\pmod q$, in which case
$(C_1,C_2)\in R_1$, or
$r_k(C_1)\not\equiv r_k(C_2)\pmod q$ for every $k$,
in which case $(C_1,C_2)\in R_2$.
These cases are mutually exclusive and exhaustive, so
\[
R_1\cap R_2=\emptyset,~
R_1\cup R_2=(\mathcal P\times\mathcal P)\setminus R_0.
\]
By definition, $R_0$ is disjoint from both $R_1$ and $R_2$.
Thus, the three relations are pairwise disjoint and have
union $\mathcal P\times\mathcal P$.

Congruence and noncongruence are symmetric, so $R_1$ and $R_2$
are symmetric, while $R_0$ is clearly symmetric.
Consequently, $R_1$ and $R_2$ classify all unordered pairs
of distinct columns into two categories.
\end{IEEEproof}
\begin{remark}
We retain the ordered notation $(C,D)\in R_e$ for the
association relations. In block counts, however, we count
blocks containing both $C$ and $D$, regardless of their order.
Thus $(C,D)$ and $(D,C)$ refer to the same counting problem,
and each block containing both columns is counted only once.
\end{remark}

To establish an association scheme, the partition alone is not sufficient: the intersection numbers must also be independent of the particular pair. The next two lemmas verify this requirement explicitly.
\begin{lemma}\label{lemma:jiaoshujuzhen}
Let \(q \ge 3\) be odd. For the parity-check matrix \(H_{(0,1,2)}(q)\), \(R_0, R_1, R_2\) form a symmetric two-class association scheme on the point set \(\mathcal{P}\) with $n_1=3(q-1), n_2=(q-1)(q-2).$
Its nontrivial intersection matrices are
\[
P_1=\begin{pmatrix}q&2(q-2)\\2(q-2)&(q-2)(q-3)\end{pmatrix},
\qquad
P_2=\begin{pmatrix}6&3(q-3)\\3(q-3)&q^2-6q+10\end{pmatrix}.
\]
\end{lemma}
\begin{IEEEproof}
Since $j=3$, by Lemma~\ref{lemma:relation_partition},
$R_0,R_1,R_2$ form a partition of $\mathcal P\times\mathcal P$,
where $R_1$ and $R_2$ give a bipartition of the column pairs
formed by any two distinct columns in the point set $\mathcal P$.

Write $N_e(C)=\{D:(C,D)\in R_e\}$ for $e=1,2$.
By Lemma~\ref{lemma:column_intersection1}, a column has
$3(q-1)$ distinct partners.
Excluding it and the distinct columns paired with it,
all remaining columns are not paired with it in any block row.
Therefore
\[
|N_1(C)|=3(q-1),~|N_2(C)|=q^2-1-3(q-1)=(q-1)(q-2).
\]
These quantities do not depend on $C$.

By definition, for $(C_1,C_2)\in R_\gamma$,
the intersection number $p_{\alpha\beta}^{\gamma}$ counts
the columns $D\in\mathcal P$ satisfying
$(C_1,D)\in R_\alpha$ and $(D,C_2)\in R_\beta$,
where $\gamma,\alpha,\beta\in\{0,1,2\}$.

When $\gamma=0$, we have $C_1=C_2$.
Since the relations are symmetric and pairwise disjoint, $p_{00}^{0}=1$, $
p_{11}^{0}=3(q-1)$, $
p_{22}^{0}=(q-1)(q-2)$, 
and all remaining intersection numbers for $\gamma=0$ are zero.

When $\gamma=1$, suppose that $C_1,C_2$ are paired
in block row $k_0$.
By the definition of $R_0$, $p_{01}^{1}=p_{10}^{1}=1$, $
p_{00}^{1}=p_{02}^{1}=p_{20}^{1}=0$. 

If $D$ is paired with both $C_1$ and $C_2$ in block row $k_0$,
Lemma~\ref{lemma:column_intersection1} gives $q-2$ choices
after excluding $C_1,C_2$.
If $D$ is paired with $C_1$ and $C_2$ in two distinct block rows
other than $k_0$, there are two choices of these block rows,
each uniquely determining a distinct column $D$.
Therefore, $p_{11}^{1}=q-2+2=q$.

By Lemma~\ref{lemma:column_intersection1}, there are $3(q-1)$
columns distinct from $C_1$ that are paired with $C_1$.
Excluding $D=C_2$ and the $q$ columns paired with both
$C_1$ and $C_2$ yields
\[
p_{12}^{1}=3(q-1)-1-q=2(q-2).
\]
Similarly, $p_{21}^{1}=2(q-2)$.
Classifying the $q^2-2$ columns other than $C_1,C_2$ then yields
\[
p_{22}^{1}=q^2-2-p_{11}^{1}-p_{12}^{1}-p_{21}^{1}=(q-2)(q-3).
\]

When $\gamma=2$, the columns $C_1,C_2$ are not paired
in any block row.
Similarly, by the definition of $R_0$, $p_{02}^{2}=p_{20}^{2}=1$, $
p_{00}^{2}=p_{01}^{2}=p_{10}^{2}=0$.

A column $D$ paired with both columns must be paired with them
in two distinct block rows.
There are $3\times2=6$ such choices, each uniquely determining
a distinct column $D$. Thus, $p_{11}^{2}=6$.

By Lemma~\ref{lemma:column_intersection1}, there are $3(q-1)$
columns distinct from $C_1$ that are paired with $C_1$.
Excluding $D=C_2$ and the $q$ columns paired with both
$C_1$ and $C_2$ yields
\[
p_{12}^{1}=3(q-1)-1-q=2(q-2).
\]
Similarly, $p_{21}^{1}=2(q-2)$.
Consequently,
\[
p_{22}^{2}=q^2-2-p_{11}^{2}-p_{12}^{2}-p_{21}^{2}=q^2-6q+10.
\]

These intersection numbers are independent of the choice
of $C_1,C_2$ and satisfy
$p_{\alpha\beta}^{\gamma}=p_{\beta\alpha}^{\gamma}$.
Therefore, $R_0,R_1,R_2$ form a two-class symmetric association
scheme on $\mathcal P$, with $R_1,R_2$ as the first and second
associate relations, respectively.
Their valencies are $n_1=3(q-1)$ and $n_2=(q-1)(q-2)$,
and the nontrivial intersection matrices are
\[
P_1=
\begin{pmatrix}
q & 2(q-2)\\
2(q-2) & (q-2)(q-3)
\end{pmatrix},
\qquad
P_2=
\begin{pmatrix}
6 & 3(q-3)\\
3(q-3) & q^2-6q+10
\end{pmatrix}.
\qedhere
\]
\end{IEEEproof}

\begin{lemma}\label{lemma:intersection_matrices2}
Let $q\ge3$. For the parity-check matrix \(H_{(0,1)}(q)\), \(R_0, R_1, R_2\) form a symmetric two-class association scheme on the point set \(\mathcal{P}\) with $n_1=2(q-1), n_2=(q-1)^2$. Its nontrivial intersection matrices are
\[
P_1=\begin{pmatrix}q-2&q-1\\q-1&(q-2)(q-1)\end{pmatrix},
\qquad
P_2=\begin{pmatrix}2&2(q-2)\\2(q-2)&(q-2)^2\end{pmatrix}.
\]
\end{lemma}
\begin{proof}
By Lemma~\ref{lemma:relation_partition}, $R_0,R_1,R_2$
are symmetric and pairwise disjoint, with union
$\mathcal P\times\mathcal P$, and $R_0$ is the diagonal relation.
For any $C\in\mathcal P$, use the notation $N_e(C)$
introduced in Lemma~\ref{lemma:jiaoshujuzhen}.
By Lemma~\ref{lemma:column_intersection2}, every column $C$
is paired with $2(q-1)$ distinct columns, while the remaining
$q^2-1-2(q-1)=(q-1)^2$ columns are not paired with it. Hence
\[
|N_1(C)|=2(q-1),~ |N_2(C)|=(q-1)^2.
\]
These quantities do not depend on $C$.

When $\gamma=0$, $(C_1,C_2)\in R_0$, so that $C_1=C_2=C$.
If $(C_1,D)\in R_0$ and $(D,C_2)\in R_0$, then necessarily
$D=C$, hence $p_{00}^{0}=1$.
If $(C_1,D)\in R_1$ and $(D,C_2)\in R_1$, then, since $R_1$
is symmetric, $D$ is any column paired with $C$,
so $p_{11}^{0}=n_1=2(q-1)$.Similarly, $p_{22}^{0}=n_2=(q-1)^2$.
By the symmetry and pairwise disjointness of the relations, $p_{12}^{0}=p_{21}^{0}=p_{01}^{0}
=p_{10}^{0}=p_{02}^{0}=p_{20}^{0}=0.$

When $\gamma=1$, suppose that $C_1,C_2$ are paired in block row $k_0$.
The definition of $R_0$ implies that $(C_1,D)\in R_0$
and $(D,C_2)\in R_0$ correspond to $D=C_1$ and $D=C_2$,
respectively. Together with $(C_1,C_2)\in R_1$ and the
pairwise disjointness of the relations, this yields $p_{01}^{1}=p_{10}^{1}=1$, $p_{00}^{1}=p_{02}^{1}=p_{20}^{1}=0.$

By Lemma~\ref{lemma:column_intersection2}, two distinct columns
are paired in at most one block row.
Since there are only two block rows, any column $D$ that is
paired with both $C_1$ and $C_2$ can be paired with them only
in block row $k_0$; otherwise, $D$ would have to be paired
with both of them in the other block row, which would force
$C_1,C_2$ to be paired in both block rows, a contradiction.
Excluding $C_1$ and $C_2$, there are $q-2$ such columns $D$,
so $p_{11}^{1}=q-2$.

Among the $2(q-1)$ columns paired with $C_1$, excluding $C_2$
and the $q-2$ columns above,
\[
p_{12}^{1}=2(q-1)-1-(q-2)=q-1.
\]
Similarly, $p_{21}^{1}=q-1$.
Excluding $C_1$ and $C_2$, the remaining $q^2-2$ columns
fall into four classes, so
\[
p_{22}^{1}
=q^2-2-p_{11}^{1}-p_{12}^{1}-p_{21}^{1}
=(q-2)(q-1).
\]

Now take $\gamma=2$, $(C_1,C_2)\in R_2$, so that $C_1,C_2$
are not paired in either block row.
Arguing as in the case $\gamma=1$,  $p_{02}^{2}=p_{20}^{2}=1$, $p_{00}^{2}=p_{01}^{2}=p_{10}^{2}=0.$

If $D$ is paired with both $C_1$ and $C_2$, then $D$ must
be paired with $C_1$ and $C_2$ in two distinct block rows.
There are $2$ choices of block rows, and each choice uniquely
determines a distinct $D$, hence $p_{11}^{2}=2$.

By Lemma~\ref{lemma:column_intersection2}, there are $2(q-1)$
distinct columns paired with $C_1$.
Since two of them are also paired with $C_2$, the remaining
$2(q-2)$ columns are not paired with $C_2$ in any block row,
$p_{12}^{2}=2(q-2)$, and similarly $p_{21}^{2}=2(q-2)$.
The $q^2-2$ columns other than $C_1,C_2$ fall into four classes, so
\[
p_{22}^{2}=q^2-2-p_{11}^{2}-p_{12}^{2}-p_{21}^{2}=(q-2)^2.
\]

The above intersection numbers are independent of the particular
choice of $C_1,C_2$, and
$p_{\alpha\beta}^{\gamma}=p_{\beta\alpha}^{\gamma}$
for $\alpha,\beta,\gamma\in\{1,2\}$.
Hence $R_0,R_1,R_2$ form a two-class symmetric association scheme
on $\mathcal P$, where $R_1$ and $R_2$ are the first and second
associate relations, respectively.
Their valencies are $n_1=2(q-1)$, $n_2=(q-1)^2$,
and the nontrivial intersection matrices are
\[
P_1=
\begin{pmatrix}
q-2 & q-1\\
q-1 & (q-2)(q-1)
\end{pmatrix},
\qquad
P_2=
\begin{pmatrix}
2 & 2(q-2)\\
2(q-2) & (q-2)^2
\end{pmatrix}.
\qedhere
\]
\end{proof}

\begin{lemma}\label{lemma:rho_relation_partition}
Let $q=3m'$ with $m'$ odd, and let $\mathcal P=\mathbb Z_q^2$ index the columns of $H_{(1,4,7)}(q)$. Define
\begin{align*}
R'_0&=\{(C,C):C\in\mathcal P\},\\
R'_1&=\{(C,D)\in\mathcal P\times\mathcal P:
D=\rho(C)\text{ or }D=\rho^2(C)\},\\
R'_2&=\{(C,D)\in\mathcal P\times\mathcal P:
D\notin\{C,\rho(C),\rho^2(C)\}\}.
\end{align*}
These relations form a symmetric two-class association scheme, with valencies $n_1=2$, $ n_2=q^2-3.$ Its nontrivial intersection matrices are
\[
P_1=\begin{pmatrix}1&0\\0&q^2-3\end{pmatrix},
\qquad P_2=\begin{pmatrix}0&2\\2&q^2-6\end{pmatrix}.
\]
\end{lemma}
\begin{IEEEproof}
For any two distinct columns \(C_1, C_2 \in \mathcal{P}\):
if \(C_2 \equiv \rho(C_1)\) or \(C_2 \equiv \rho^2(C_1) \pmod{3m'}\), then \((C_1, C_2) \in R_1'\); otherwise \((C_1, C_2) \in R_2'\). These two cases are mutually exclusive and exhaust all pairs of distinct columns, so $R_1' \cap R_2' = \emptyset$, $
R_1' \cup R_2' = (\mathcal{P} \times \mathcal{P}) \setminus R_0'.$

If \((C_1, C_2) \in R_1'\), then, since \(\rho^3 = \mathrm{id}\), \(C_2 \equiv \rho(C_1) \pmod{3m'}\) implies \(C_1 \equiv \rho^2(C_2) \pmod{3m'}\), and \(C_2 \equiv \rho^2(C_1) \pmod{3m'}\) implies \(C_1 \equiv \rho(C_2) \pmod{3m'}\). Hence \((C_2, C_1) \in R_1'\),  \(R_1'\) is symmetric.

If \((C_1, C_2) \in R_2'\), then \((C_2, C_1)\) cannot belong to \(R_1'\); otherwise the symmetry of \(R_1'\) would give \((C_1, C_2) \in R_1'\), a contradiction. Since \(C_1 \neq C_2\), it follows that \((C_2, C_1) \in R_2'\),  \(R_2'\) is symmetric. By definition, \(R_0'\) is clearly symmetric. Hence \(R_1'\) and \(R_2'\) give a bipartition of the column pairs formed by any two distinct columns.

For any $C\in\mathcal P$, let
$N_e(C)=\{D\in\mathcal P:(C,D)\in R_e'\}$, $e=1,2$.
The only other columns belonging to the same $\rho$-paired
column set as $C$ are $\rho(C)$ and $\rho^2(C)$,
while the remaining $q^2-3$ columns belong to different column sets.
Hence
\[
|N_1(C)|=2,~ |N_2(C)|=q^2-3.
\]
These quantities do not depend on $C$.

When $\gamma=0$, $C_1=C_2=C$.
By the symmetry of the relations, $p_{00}^{0}$ counts only $D=C$,
while $p_{11}^{0}$ and $p_{22}^{0}$ count the distinct columns
that belong, and do not belong, respectively, to the same
$\rho$-paired column set as $C$. Hence $p_{00}^{0}=1$, $p_{11}^{0}=2$, $p_{22}^{0}=q^2-3$.
Since the relations are pairwise disjoint, all remaining
$p_{\alpha\beta}^{0}$ with $\alpha\ne\beta$ are zero.

When $\gamma=1$, $C_1$ and $C_2$ belong to the same
$\rho$-paired column set.
By the definition of $R_0'$ and the pairwise disjointness
of the relations, $p_{01}^{1}=p_{10}^{1}=1$, $
p_{00}^{1}=p_{02}^{1}=p_{20}^{1}=0$.

This column set contains exactly one column other than
$C_1$ and $C_2$, so $p_{11}^{1}=1$.
Since a column belonging to the same column set as one of them
cannot belong to a different column set from the other,
$p_{12}^{1}=p_{21}^{1}=0$.
The remaining $q^2-3$ columns all belong to different column sets
from $C_1$ and $C_2$, so $p_{22}^{1}=q^2-3$.

When $\gamma=2$, $C_1$ and $C_2$ belong to different
$\rho$-paired column sets.
Arguing as in the case $\gamma=1$, $p_{02}^{2}=p_{20}^{2}=1$, $
p_{00}^{2}=p_{01}^{2}=p_{10}^{2}=0$.

There is no column $D$ that belongs to the same column set
as both $C_1$ and $C_2$, so $p_{11}^{2}=0$.
The other two columns belonging to the same column set as $C_1$
all belong to different column sets from $C_2$,
so $p_{12}^{2}=2$, and similarly $p_{21}^{2}=2$.
The columns $D$ that belong to different column sets from both
$C_1$ and $C_2$ are precisely those outside these two column sets;
excluding the six columns in them yields $p_{22}^{2}=q^2-6$.

The above intersection numbers are independent of the particular
choice of $C_1,C_2$, and
$p_{\alpha\beta}^{\gamma}=p_{\beta\alpha}^{\gamma}$
for $\alpha,\beta,\gamma\in\{1,2\}$.
Hence $R_0',R_1',R_2'$ form a two-class symmetric association
scheme on $\mathcal P$, where $R_1'$ and $R_2'$ are the first
and second associate relations, respectively.
The valencies are $n_1=2$, $n_2=q^2-3$,
and the nontrivial intersection matrices are
\[
P_1=
\begin{pmatrix}
1 & 0\\
0 & q^2-3
\end{pmatrix},
\qquad
P_2=
\begin{pmatrix}
0 & 2\\
2 & q^2-6
\end{pmatrix}.
\qedhere
\]
\end{IEEEproof}

\begin{remark}
The same counting convention applies to $R_1',R_2'$:
although we use the ordered notation $(C,D)\in R_e'$,
each block containing both $C$ and $D$ is counted once,
regardless of their order.
\end{remark}

We now count the supports through a prescribed coordinate pair. The three-block-row case requires an additional structural fact: its weight-six supports have a unique bipartition. Related partitions occur in the analysis of termatiko sets for array-based measurement matrices~\cite{yakimenka2020}. We give the complete congruence argument needed here for arbitrary odd $q$, including composite orders.

\begin{lemma}\label{lemma:two_partite_structure1}
Let $q\ge3$ be odd. Every weight-six support $S$ for $H_{(0,1,2)}(q)$ has a unique unordered partition $S=A\cup H$ such that:
\begin{enumerate}
\item $|A|=|H|=3$;
\item distinct columns within either part are unpaired in every block row;
\item every column in $A$ is paired with every column in $H$ in exactly one block row.
\end{enumerate}
In particular, the three partners of each column in $S$ are precisely the columns in the other part.
\end{lemma}
\begin{IEEEproof}
Using the column representation from
Lemma~\ref{lemma:min_distance1}, $C_{uw}=(h_w-a_u,a_u)$.
By Lemma~\ref{lemma:matching_structure1},
the six columns in $S$ occupy three distinct row positions
$a_1,a_2,a_3$ and $h_1,h_2,h_3$ in the block rows $k=1,2$,
respectively.
Taking these two sets of positions as the row and column indices,
respectively, the six columns correspond to six occupied positions
in a $3\times3$ array, as shown in Table~\ref{tab:pair_pos}.

\begin{table}[htbp]
\centering
\caption{Columns indexed by their positions in the first two block rows}
\label{tab:pair_pos}
\begin{tabular}{c|ccc}
& $h_1$ & $h_2$ & $h_3$\\
\hline
$a_1$ & $C_{11}$ & $C_{12}$ & $C_{13}$\\
$a_2$ & $C_{21}$ & $C_{22}$ & $C_{23}$\\
$a_3$ & $C_{31}$ & $C_{32}$ & $C_{33}$
\end{tabular}
\end{table}

Since each $a_u$ and each $h_w$ occurs exactly twice,
the three columns $C_{uw}$ not in $S$ have pairwise distinct
$u$-indices and pairwise distinct $w$-indices.
By suitably relabeling $h_1,h_2,h_3$, they can be written as
$C_{11},C_{22},C_{33}$. Hence $S=\{C_{uw}:u,w\in\{1,2,3\},\ u\ne w\}$.

In block row $k=3$,
$r_3(C_{uw})\equiv2h_w-a_u\pmod q$.
By Lemma~\ref{lemma:matching_structure1},
the six columns form exactly three paired column pairs;
by Lemma~\ref{lemma:edge_disjoint1},
the two columns in a paired column pair cannot have the same
$a_u$ or $h_w$, since otherwise they would already be paired
in block row $k=1$ or $k=2$.

Therefore, $C_{12}$ can only be paired with $C_{21},C_{31},C_{23}$.
If it is paired with $C_{21}$, then $C_{13}$ can be paired with
$C_{31}$ or $C_{32}$, and the remaining two columns are paired
accordingly; if it is paired with $C_{31}$, then $C_{13}$ can
only be paired with $C_{21}$, and the remaining pair is
$(C_{23},C_{32})$; if it is paired with $C_{23}$, then similarly
the remaining pairs are $(C_{13},C_{31})$ and $(C_{21},C_{32})$.
Hence the only pairings satisfying the above restrictions are
\[
\begin{aligned}
&\{(C_{12},C_{21}),(C_{13},C_{31}),(C_{23},C_{32})\},~\{(C_{12},C_{21}),(C_{13},C_{32}),(C_{23},C_{31})\},\\
&\{(C_{12},C_{31}),(C_{13},C_{21}),(C_{23},C_{32})\},~
\{(C_{12},C_{23}),(C_{13},C_{31}),(C_{21},C_{32})\}.
\end{aligned}
\]
Each of these pairings contains a paired column pair
of the form $(C_{uw},C_{wu})$.

Suppose that the paired column pairs in block row $k=3$
are not all of the form $(C_{uw},C_{wu})$.
By applying the same permutation to the indices of $a$ and $h$,
we may assume that one of them is $(C_{12},C_{21})$.
In this case, $C_{13}$ cannot be paired with $C_{31}$;
otherwise the remaining pair $(C_{23},C_{32})$ would also
be of the above form.
Moreover, since $C_{13}$ and $C_{23}$ have the same $h_w$,
they cannot be paired.
Hence the remaining two pairs must be $(C_{13},C_{32})$
and $(C_{23},C_{31})$.
By the definition of pairing,
\[
\begin{cases}
    2h_2-a_1\equiv2h_1-a_2\pmod q\\
2h_3-a_1\equiv2h_2-a_3\pmod q\\
2h_3-a_2\equiv2h_1-a_3\pmod q
\end{cases}
\]
Subtracting the first equation from the last two equations,
respectively, gives
\[
\begin{cases}
    a_2-a_1\equiv2(h_1-h_2)\pmod q\\
a_2-a_1\equiv2(h_2-h_1)\pmod q
\end{cases}
\]
and hence $4(h_1-h_2)\equiv0\pmod q$.
Since $q$ is odd, we have $h_1\equiv h_2\pmod q$,
which contradicts the fact that they correspond to distinct
row positions.
Therefore, the paired column pairs in block row $k=3$
can only be $\{(C_{12},C_{21}),(C_{13},C_{31}),(C_{23},C_{32})\}$.
Its equations imply $a_1+2h_1\equiv a_2+2h_2\equiv a_3+2h_3\equiv\eta\pmod q$ for some $\eta\in\mathbb Z_q$.

Set
\[
A=\{C_{12},C_{23},C_{31}\},~
H=\{C_{21},C_{32},C_{13}\}.
\]
The paired column pairs in block row 1 are $(C_{12},C_{13})$, $
(C_{21},C_{23})$, $
(C_{31},C_{32})$;
those in block row 2 are $(C_{21},C_{31})$, $
(C_{12},C_{32})$, $
(C_{13},C_{23})$;
and those in block row 3 are $(C_{12},C_{21})$, $
(C_{13},C_{31})$, $
(C_{23},C_{32})$.
These are exactly the nine cross-pairs between $A$ and $H$.
No two columns within either set are paired in any block row.
Finally, once any column is assigned to one set, its three
paired columns must belong to the other, and the remaining
two columns must belong to the same set as the chosen column.
Hence the unordered bipartition is unique.
Hence the bipartition is unique up to exchanging $A$ and $H$.
\end{IEEEproof}

With the codeword support structure, the classification of column pairs, and the associated scheme established above, the parameters of the corresponding partially balanced incomplete block design are further computed below.
\begin{lemma}\label{lemma:param_calc1}
Let \(q\ge3\) be odd, and let the supports of all weight-six codewords
of the code defined by the parity-check matrix \(H_{(0,1,2)}(q)\)
be taken as blocks. With respect to the association relations
\(R_1,R_2\), the parameters are
\[
\lambda_1=q-2,~
\lambda_2=2,~
r=(q-1)(q-2),~
b=\frac{q^2(q-1)(q-2)}{6}.
\]
\end{lemma}
\begin{IEEEproof}
Let \(C_\mu=(i_\mu,x_\mu)\) for \(\mu=1,2\), and suppose \((C_1,C_2)\in R_2\).
Any weight-six codeword support \(S\) containing both
has a unique unordered bipartition \(\{A,H\}\) with \(|A|=|H|=3\)
by Lemma~\ref{lemma:two_partite_structure1}.
Since \(C_1\) and \(C_2\) are not paired in any block row,
they must belong to the same subset; assume without loss of generality
that both belong to \(A\). Their paired columns in the three block rows
are then exactly the three columns in \(H\).

Let \(K=\{1,2,3\}\), and define bijections
\[
f_\mu:K\to H,~
f_\mu(k)=\text{the column paired with }C_\mu\text{ in block row }k,~ \mu=1,2.
\]
Then \(\sigma=f_2^{-1}\circ f_1\) is a permutation of \(K\).
If \(\sigma(k)=k\), then \(f_1(k)=f_2(k)\),
that is, \(C_1\) and \(C_2\) have the same paired column in that block row,
and hence they are also paired in that block row, contradicting \((C_1,C_2)\in R_2\).
Therefore, \(\sigma\) has no fixed point and can only be \((123)\) or \((132)\).

The following shows that the two permutations each correspond uniquely to a weight-six codeword support containing \(C_1\) and \(C_2\). Using the notation \(C_{uw}=(h_w-a_u,a_u)\) from Lemma~\ref{lemma:two_partite_structure1}, modulo \(q\),
\[
r_1(C_{uw})\equiv a_u,~
r_2(C_{uw})\equiv h_w,~
r_3(C_{uw})\equiv2h_w-a_u.
\]
Since \(q\) is odd, specifying one row position in each of any two distinct block rows uniquely determines a column.

For \(\sigma=(123)\), set \(a_\mu\equiv r_1(C_\mu)\pmod q\) and
\(h_{\mu+1}\equiv r_2(C_\mu)\pmod q\) for \(\mu=1,2\).
Then \(C_1=C_{12}\) and \(C_2=C_{23}\) in the above notation.
Since \((C_1,C_2)\in R_2\), we have $a_1\not\equiv a_2$, $
h_2\not\equiv h_3$, $2h_2-a_1\not\equiv2h_3-a_2\pmod q.$

\emph{Case 1: \(\sigma=(123)\).}

All computations below are in \(\mathbb Z_q\).
The identity \(f_1(1)=f_2(2)\) uniquely determines \(C_{13}\).
Similarly, \(f_1(2)=f_2(3)\) and \(f_1(3)=f_2(1)\) uniquely
determine \(C_{32}\) and \(C_{21}\), respectively, with
\[
a_3=a_2+2(h_2-h_3),~
h_1=h_2+\frac{a_2-a_1}{2}.
\]
To complete the pairings in the first two block rows,
the remaining column must have positions \(a_3\) and \(h_1\),
so it is uniquely determined as \(C_{31}\). Moreover, $r_3(C_{31})\equiv 2h_1-a_3\equiv 2h_3-a_1\equiv r_3(C_{13}) \pmod{q}$, 
which completes the pairing in the third block row.
Thus the unique candidate is
\[
S_1=\{C_{12},C_{13},C_{21},C_{23},C_{31},C_{32}\}.
\]

Since \(h_2\ne h_3\) and \(a_1\ne a_2\), we have
\(a_3\ne a_2\) and \(h_1\ne h_2\).
If \(a_3=a_1\) or \(h_1=h_3\), then
\(2h_2-a_1=2h_3-a_2\), contradicting \((C_1,C_2)\in R_2\).
Hence \(a_1,a_2,a_3\) are pairwise distinct, as are \(h_1,h_2,h_3\), so the six columns are distinct.
They form three paired column pairs in each block row;
thus \(S_1\) is a weight-six codeword support.
Since every additional column is uniquely determined,
\(S_1\) is the unique support corresponding to \(\sigma=(123)\).

\emph{Case 2: \(\sigma=(132)\).}

Again, all computations are in \(\mathbb Z_q\).
The identity \(f_1(1)=f_2(3)\) uniquely determines \(C_{11}\),
with
\[
h_1=h_3+\frac{a_1-a_2}{2}.
\]
Similarly, \(f_1(2)=f_2(1)\) and \(f_1(3)=f_2(2)\) uniquely
determine \(C_{22}\) and \(C_{33}\), respectively,
with
\[
a_3=a_1+2(h_3-h_2).
\]
To complete the pairings in the first two block rows,
the remaining column must be \(C_{31}\). Moreover, $r_3(C_{31})\equiv2h_1-a_3\equiv2h_2-a_2
\equiv r_3(C_{22})\pmod q$, 
which completes the pairing in the third block row.
Thus the unique candidate is
\[
S_2=\{C_{12},C_{23},C_{11},C_{22},C_{33},C_{31}\}.
\]

Since \(h_2\ne h_3\) and \(a_1\ne a_2\), we have
\(a_3\ne a_1\) and \(h_1\ne h_3\).
If \(a_3=a_2\) or \(h_1=h_2\), then
\(2h_2-a_1=2h_3-a_2\), contradicting \((C_1,C_2)\in R_2\).
Hence \(a_1,a_2,a_3\) are pairwise distinct,
as are \(h_1,h_2,h_3\), so the six columns are distinct.
They form three paired column pairs in each block row;
thus \(S_2\) is a weight-six codeword support.
Since every additional column is uniquely determined,
\(S_2\) is the unique support corresponding to \(\sigma=(132)\).

Conversely, any support containing \(C_1,C_2\) uniquely determines \(f_1,f_2\), and hence \(\sigma\).
The two permutations therefore yield distinct supports
and exhaust all possibilities. Thus \(\lambda_2=2\).

Next fix \((C_1,C_2)\in R_1\), paired in block row \(k'\).
Choose another block row \(\alpha\), and denote the remaining one
by \(\beta\). For any weight-six codeword support \(S\) containing
both, if one exists, Lemma~\ref{lemma:matching_structure1}
gives three occupied positions in each block row, each occurring twice.
Denote those in block rows \(k'\) and \(\alpha\) by
\(a_1,a_2,a_3\) and \(h_1,h_2,h_3\), respectively.
As established above, the conditions
\(r_{k'}(C_{uw})\equiv a_u\) and
\(r_\alpha(C_{uw})\equiv h_w\pmod q\)
uniquely determine a column \(C_{uw}\).

Since \(r_1(C)-2r_2(C)+r_3(C)\equiv0\pmod q\) and \(q\) is odd,
we may write
\[
r_\beta(C_{uw})\equiv(1-\delta)a_u+\delta h_w\pmod q,
\]
where \(\delta\) depends only on the choice of block rows,
and both \(\delta\) and \(1-\delta\) are invertible in \(\mathbb Z_q\).

Label \(C_1=C_{12}\) and \(C_2=C_{13}\).
By Lemma~\ref{lemma:matching_structure1}, the support occupies
two positions in each row and column of its \(3\times3\) array.
Thus \(C_{11}\) is omitted, and after interchanging \(a_2,a_3\)
if necessary, the other omitted positions are \(C_{22},C_{33}\).
Let \(F=C_{32}\) be the column paired with \(C_1\) in block row \(\alpha\).
By Lemma~\ref{lemma:two_partite_structure1}, the bipartition is
\[
A=\{C_{12},C_{23},C_{31}\},\qquad
H=\{C_{13},C_{21},C_{32}\}.
\]
Since \(F,C_2\in H\), they cannot be paired in any block row.

There are \(q-1\) columns other than \(C_1\) paired with \(C_1\)
in block row \(\alpha\). Exactly one, denoted by \(F_0\),
satisfies \(r_\beta(F_0)\equiv r_\beta(C_2)\pmod q\),
since positions in block rows \(\alpha,\beta\) uniquely determine
a column. Moreover, \(F_0\ne C_1\) because \(C_1,C_2\) are not
paired in block row \(\beta\). Excluding \(F_0\) leaves \(q-2\)
candidates for \(F\). None is paired with \(C_2\) in block row
\(\alpha\), since \(h_2\ne h_3\), or in block row \(k'\), since
this would force it to equal \(C_1\).

For any such \(F=C_{32}\), the values \(a_1,h_2,h_3,a_3\) are fixed.
By Lemmas~\ref{lemma:edge_disjoint1}
and~\ref{lemma:two_partite_structure1},
the paired column pairs in block row \(\beta\) must be $(C_{12},C_{21}),$ $
(C_{13},C_{31}),$ $
(C_{23},C_{32}).$
The latter two pairing conditions give
\[
\begin{cases}
    (1-\delta)a_2+\delta h_3 \equiv(1-\delta)a_3+\delta h_2\pmod q\\
(1-\delta)a_1+\delta h_3 \equiv(1-\delta)a_3+\delta h_1\pmod q
\end{cases}
\]
Since \(1-\delta\) and \(\delta\) are invertible,
these uniquely determine \(a_2\) and \(h_1\), respectively.
Subtracting yields
\[
(1-\delta)(a_2-a_1)+\delta(h_1-h_2)\equiv0\pmod q,
\]
so \(r_\beta(C_{12})\equiv r_\beta(C_{21})\pmod q\),
and the remaining pairing condition holds automatically.

It remains to verify that the six columns are distinct.
Since \(F\ne C_1\), we have \(a_3\ne a_1\); also,
\(h_2\ne h_3\) because \(C_1,C_2\) are not paired in block row \(\alpha\).
The first equation gives \(a_2\ne a_3\).
If \(a_2=a_1\), it would imply $r_\beta(F)\equiv r_\beta(C_2)\pmod q$, 
contrary to the choice of \(F\).
Similarly, the second equation gives \(h_1\ne h_3\),
while \(h_1=h_2\) would imply the same forbidden congruence.
Thus \(a_1,a_2,a_3\) are pairwise distinct,
as are \(h_1,h_2,h_3\), so the six columns are distinct.
Together with the established pairings in all three block rows, this proves that they form a weight-six codeword support.

Every support containing \(C_1,C_2\) uniquely determines an
admissible \(F\), and each admissible \(F\) uniquely determines
such a support. Hence these supports are in bijection with
the \(q-2\) admissible choices of \(F\), giving \(\lambda_1=q-2\).

In summary, the values of \(\lambda_1\) and \(\lambda_2\) are determined solely by the association classes \(R_1\) and \(R_2\) to which the column pair \((C_1,C_2)\) belongs, and are independent of the specific positions of \(C_1\) and \(C_2\). Hence both \(\lambda_1\) and \(\lambda_2\) are constants.

Fix \(P\in\mathcal P\), and let \(r(P)\) denote the number of blocks containing \(P\).
By Lemma~\ref{lemma:two_partite_structure1},
each such block contains exactly \(3\) columns paired with \(P\)
and \(2\) columns unpaired with it in every block row.
Hence the total numbers of occurrences of the corresponding column pairs
in these blocks are \(3r(P)\) and \(2r(P)\), respectively.
On the other hand, by Lemma~\ref{lemma:column_intersection1},
there are \(3(q-1)\) and \((q-1)(q-2)\) such columns, respectively,
and each of them lies with \(P\) in \(\lambda_1\) and \(\lambda_2\) blocks, respectively.
Thus $3r(P)=3(q-1)\lambda_1$ and $2r(P)=(q-1)(q-2)\lambda_2$.
Substituting \(\lambda_1=q-2\) and \(\lambda_2=2\) gives
\(r(P)=(q-1)(q-2)\), independently of the choice of \(P\).
Hence \(r=(q-1)(q-2)\).
Finally, since each block contains \(6\) points and each point lies in \(r\) blocks,
\(6b=q^2r\), which yields
\[
b=\frac{q^2(q-1)(q-2)}{6}.
\qedhere
\]
\end{IEEEproof}

For $H_{(0,1)}(q)$, each column is uniquely determined by its
positions in the two block rows. Weight-four codeword supports
form rectangles in this coordinate array, while weight-six
codeword supports occupy six positions in a $3\times3$ subarray, with exactly one position omitted from each row and column. These descriptions yield the following two counting results.
\begin{lemma}\label{lemma:param_calc2}
Let $q\ge3$, and let the supports of all weight-four codewords
of the code defined by the parity-check matrix $H_{(0,1)}(q)$
be taken as blocks. With respect to the association relations
$R_1,R_2$, the parameters are
\[
\lambda_1=q-1,~
\lambda_2=1,~
r=(q-1)^2,~
b=\frac{q^2(q-1)^2}{4}.
\]
\end{lemma}
\begin{IEEEproof}
Take any $(C_1,C_2)\in R_2$, and write
$\alpha_t\equiv r_1(C_t)$ and $\beta_t\equiv r_2(C_t)\pmod q$
for $t=1,2$.
Using the notation $C_{uw}=(\beta_w-\alpha_u,\alpha_u)$
from Lemma~\ref{lemma:min_distance2}, it follows that
$C_1=C_{11}$ and $C_2=C_{22}$, with
$\alpha_1\not\equiv\alpha_2$ and
$\beta_1\not\equiv\beta_2\pmod q$.

By Lemma~\ref{lemma:matching_structure},
a weight-four codeword support containing both must occupy
each of $\alpha_1,\alpha_2$ and $\beta_1,\beta_2$ exactly twice,
so the remaining two columns can only be $C_{12}$ and $C_{21}$.
These four columns are distinct, and in each of the two block rows
each occupied row position is occupied twice, so they indeed
form a valid support. Hence the unique block is $\{C_{11},C_{12},C_{21},C_{22}\}$, and therefore $\lambda_2=1$.

Next consider $(C_1,C_2)\in R_1$.
By Lemma~\ref{lemma:edge_disjoint2},
the two columns are paired in exactly one block row.
If they are paired in block row $k=1$,
write $C_1=C_{11}$ and $C_2=C_{12}$,
with $\beta_1\not\equiv\beta_2\pmod q$.

By Lemma~\ref{lemma:matching_structure},
the remaining two columns must occupy the same position
$\alpha_2\in\mathbb Z_q\setminus\{\alpha_1\}$ in block row $k=1$,
and must occupy $\beta_1,\beta_2$, respectively, in block row $k=2$.
Hence they can only be $C_{21}$ and $C_{22}$.
Each $\alpha_2$ uniquely determines a valid support
$\{C_{11},C_{12},C_{21},C_{22}\}$,
and distinct choices correspond to distinct blocks,
so there are $q-1$ blocks in total.

If the two columns are paired in block row $k=2$, the map
$\varphi_1(i,x)=(-i,x+i)$ satisfies $\varphi_1^2=\mathrm{id}$
and interchanges the row positions of the two block rows,
and hence preserves codeword supports and their weights.
Therefore, the number of blocks in this case is the same,
and thus $\lambda_1=q-1$.

In summary, the values of $\lambda_1$ and $\lambda_2$
are determined solely by the association classes $R_1$ and $R_2$
to which the column pair $(C_1,C_2)$ belongs,
and are independent of the specific positions of $C_1$ and $C_2$.
Hence both $\lambda_1$ and $\lambda_2$ are constants.

Fix $P\in\mathcal P$, and let $r(P)$ denote the number of blocks
containing $P$.
By Lemma~\ref{lemma:matching_structure}
and Lemma~\ref{lemma:edge_disjoint2},
each such block contains exactly $2$ columns paired with $P$
and $1$ column unpaired with it in every block row.
Hence the total numbers of occurrences of the corresponding
column pairs are $2r(P)$ and $r(P)$, respectively.
On the other hand, by Lemma~\ref{lemma:column_intersection2},
there are $2(q-1)$ and $(q-1)^2$ such columns, respectively,
and each of them lies with $P$ in $\lambda_1$ and $\lambda_2$
blocks, respectively. Thus $2r(P)=2(q-1)\lambda_1$ and $
r(P)=(q-1)^2\lambda_2.$
Substituting $\lambda_1=q-1$ and $\lambda_2=1$ gives
$r(P)=(q-1)^2$, independently of the choice of $P$.
Hence $r=(q-1)^2$.
Finally, since each block contains $4$ points
and each point lies in $r$ blocks,
$4b=q^2r$, which yields
\[
b=\frac{q^2(q-1)^2}{4}.
\qedhere
\]
\end{IEEEproof}

\begin{lemma}\label{lemma:param_calc3}
Let $q\ge3$, and let the supports of all weight-six codewords
of the code defined by the parity-check matrix $H_{(0,1)}(q)$
be taken as blocks. With respect to the association relations
$R_1,R_2$, the parameters are
\[
\lambda_1=(q-1)(q-2)^2,~\lambda_2=3(q-2)^2,~
r=(q-1)^2(q-2)^2,~ b=\frac{q^2(q-1)^2(q-2)^2}{6}.
\]
\end{lemma}
\begin{IEEEproof}
Take any two distinct columns \(C_1=(i_1,x_1)\) and \(C_2=(i_2,x_2)\).
Using the notation \(C'_{uw}=(h_w-a_u,a_u)\) from Lemma~\ref{lemma:min_distance2},
where \(u,w\in\{1,2,3\}\), it follows from \eqref{eq:r_k(C)} that
\(r_1(C'_{uw})\equiv a_u\) and \(r_2(C'_{uw})\equiv h_w\pmod q\).

By Lemma~\ref{lemma:matching_structure}, a weight-six support
occupies three distinct row positions in each of the two block rows,
and each position is occupied exactly twice.
After choosing $a_1,a_2,a_3$ and $h_1,h_2,h_3$,
the nine candidate columns are arranged as shown in
Table~\ref{tab:weight6_array}.

\begin{table}[htbp]
\centering
\caption{Position array for weight-six codeword supports}
\label{tab:weight6_array}
\begin{tabular}{c|ccc}
& $h_1$ & $h_2$ & $h_3$\\
\hline
$a_1$ & $C_{11}'$ & $C_{12}'$ & $C_{13}'$\\
$a_2$ & $C_{21}'$ & $C_{22}'$ & $C_{23}'$\\
$a_3$ & $C_{31}'$ & $C_{32}'$ & $C_{33}'$
\end{tabular}
\end{table}

Three columns must be deleted so that their $a_u$ values
are pairwise distinct, as are their $h_w$ values.
Conversely, every such deletion leaves six distinct columns,
with each selected row position occupied twice,
so the remaining columns form a valid support.
Each support also uniquely determines the chosen row positions
and the deleted columns.

First consider \((C_1,C_2)\in R_2\).
Write \(C_1=C'_{11}\) and \(C_2=C'_{22}\),
where \(a_1\not\equiv a_2\) and \(h_1\not\equiv h_2\pmod q\).
The new row positions \(a_3,h_3\) each have \(q-2\) choices.
Since \(C'_{11}\) and \(C'_{22}\) must be retained,
there are exactly three possible deletions: $\{C'_{12},C'_{21},C'_{33}\}$, $\{C'_{12},C'_{23},C'_{31}\}$, 
$\{C'_{13},C'_{21},C'_{32}\}$.
Hence \(\lambda_2=3(q-2)^2\).

Next consider \((C_1,C_2)\in R_1\).
By Lemma~\ref{lemma:edge_disjoint2}, the two columns are paired
in exactly one block row.
If they are paired in block row \(k=1\), write
\(C_1=C'_{11}\) and \(C_2=C'_{12}\).
The choices of \(\{a_2,a_3\}\) and \(h_3\) have
\(\binom{q-1}{2}\) and \(q-2\) possibilities, respectively.
After fixing an ordering of the chosen \(\{a_2,a_3\}\),
the column \(C'_{13}\) must be deleted,
so the possible deletions are exactly $\{C'_{13},C'_{21},C'_{32}\}$, $
\{C'_{13},C'_{22},C'_{31}\}.$
Thus the number of blocks in this case is \(2\binom{q-1}{2}(q-2)\).
If the two columns are paired in block row \(k=2\), the bijection
\(\varphi_2(i,x)=(-i,x+i)\) interchanges the row positions of the
two block rows and preserves codeword supports and their weights,
so the count is the same.
Therefore \(\lambda_1=(q-1)(q-2)^2\).

In summary, the values of \(\lambda_1\) and \(\lambda_2\) are determined solely by the association classes \(R_1\) and \(R_2\) to which the column pair \((C_1,C_2)\) belongs, and are independent of the specific positions of \(C_1\) and \(C_2\). Hence both \(\lambda_1\) and \(\lambda_2\) are constants.

Fix \(P\in\mathcal P\), and let \(r(P)\) denote the number of blocks
containing \(P\).
By Lemma~\ref{lemma:matching_structure} and Lemma~\ref{lemma:edge_disjoint2},
each such block contains \(2\) columns paired with \(P\)
and \(3\) columns unpaired with it in every block row.
By Lemma~\ref{lemma:column_intersection2},
there are \(2(q-1)\) and \((q-1)^2\) such columns, respectively,
and each of them lies with \(P\) in \(\lambda_1\) and \(\lambda_2\)
blocks, respectively.
Hence $2r(P)=2(q-1)\lambda_1$ and $3r(P)=(q-1)^2\lambda_2.$
Thus \(r(P)=(q-1)^2(q-2)^2\), independently of \(P\).
Finally, since each block contains six points and each point lies in \(r\) blocks,
\(6b=q^2r\), which yields \[
r=(q-1)^2(q-2)^2,~b=\frac{q^2(q-1)^2(q-2)^2}{6}.
\]
\end{IEEEproof}

\begin{lemma}\label{lemma:rho_param_calc}
Let \(q\equiv3\pmod6\) with \(q\ge3\), and let the supports of all
weight-four codewords of the code defined by the parity-check matrix
\(H_{(1,4,7)}(q)\) be taken as blocks. With respect to the association
relations \(R_1',R_2'\), the parameters are
\[
\lambda_1=q^2-3,~
\lambda_2=4,~
r=2(q^2-3),~
b=\frac{q^2(q^2-3)}{2}.
\]
\end{lemma}
\begin{IEEEproof}
By Lemma~\ref{lemma:two_rho_set_matching}, the weight-four
codeword supports are exactly the unions of two-element
subsets from two distinct \(\rho\)-paired column sets. There are \(q^2/3\) such sets of size three.
For a first-associate pair, both columns are in the same \(\rho\)-paired column set. Choose the other \(\rho\)-paired column set and then two of its three columns. This gives \[
\lambda_1=\left(\frac{q^2}{3}-1\right)\binom32=q^2-3.
\]

For a second-associate pair, the columns are in different \(\rho\)-paired column sets. A support must contain one further column from each \(\rho\)-paired column set, giving \(\lambda_2=2\cdot2=4\).

These counts depend only on the associate class of the pair,
not on the particular pair chosen.
Thus $\lambda_1$ and $\lambda_2$ are constant.

For a fixed column, there are two choices for its companion in its own \(\rho\)-paired column set, followed by \((q^2/3-1)\binom32\) choices for the pair in the other \(\rho\)-paired column set. Therefore \[
r=2\left(\frac{q^2}{3}-1\right)\binom32=2(q^2-3).
\]
All counts are independent of the chosen columns.
Finally, gives $4b=q^2r$, hence \[
b=\frac{q^2(q^2-3)}{2}.
\]
\end{IEEEproof}

We can now complete the main proofs by identifying the schemes geometrically and combining them with the support counts.
\begin{IEEEproof}[Proof of Theorem~\ref{thm:pbiBD_structure1}]
The point set has size $v=q^2$ and every block has size six. Identify $C=(i,x)$ with the cell $(a,h)=(x,x+i)$ of a $q\times q$ array. The three block-row positions become $r_1=a,$ $ r_2=h,$ $ r_3=2h-a.$
The array $L(a,h)=2h-a$ is a Latin square over $\mathbb Z_q$: fixing $h$ gives a permutation in $a$, and fixing $a$ gives a permutation in $h$ because $2$ is invertible. Thus first associates are precisely cells sharing a row, column, or Latin-square symbol. Lemmas~\ref{lemma:relation_partition} and~\ref{lemma:jiaoshujuzhen} identify the resulting scheme as $L_3(q)$.
Lemma~\ref{lemma:param_calc1} gives constant replication and the two pair multiplicities, so the supports form a PBIBD(2) with parameters \[
\left(\frac{q^2(q-1)(q-2)}6,\ q^2,\ 6,\ (q-1)(q-2),\ q-2,\ 2\right).
\]
The minimum-distance assertion is Lemma~\ref{lemma:min_distance1}.
\end{IEEEproof}

\begin{IEEEproof}[Proof of Theorem~\ref{thm:pbiBD_structure2}]
Write each column as $(\beta-\alpha,\alpha)$ and identify it with cell $(\alpha,\beta)$. Two columns are paired if and only if their cells share a row or a column. Lemmas~\ref{lemma:relation_partition} and~\ref{lemma:intersection_matrices2} therefore give the Latin-square-type $L_2(q)$ scheme. The relations depend only on the point coordinates, not on the selected support weight.
For the weight-four supports, Lemma~\ref{lemma:param_calc2} gives a PBIBD(2) with parameters \[
\left(\frac{q^2(q-1)^2}4,\ q^2,\ 4,\ (q-1)^2,\ q-1,\ 1\right).
\]
Lemma~\ref{lemma:min_distance2} gives minimum distance four.
\end{IEEEproof}

\begin{IEEEproof}[Proof of Theorem~\ref{thm:pbiBD_structure3}]
Use the same point set and $L_2(q)$ association scheme as in the preceding proof, but take all weight-six supports as blocks. Lemma~\ref{lemma:param_calc3} gives constant replication and pair multiplicities, with parameters \[
\left(\frac{q^2(q-1)^2(q-2)^2}6,\ q^2,\ 6,\
(q-1)^2(q-2)^2,\ (q-1)(q-2)^2,\ 3(q-2)^2\right).
\]
For $q\ge3$, the pair multiplicities are equal precisely when $q-1=3$, that is, $q=4$. In that case every pair lies in 12 blocks, giving a $2$-$(16,6,12)$ design. Otherwise the two multiplicities are distinct.
\end{IEEEproof}

\begin{IEEEproof}[Proof of Theorem~\ref{thm:weight4_pbibd_q3mod6}]
Write $q=3m'$ with $m'$ odd. The $\rho$-paired column sets partition the $q^2$ coordinates into $q^2/3$ groups of size three. By Lemma~\ref{lemma:rho_relation_partition}, first associates are distinct points in one group and second associates belong to different groups. This is the group-divisible two-class scheme.
Lemma~\ref{lemma:rho_param_calc} shows that the weight-four supports form a PBIBD(2) with parameters \[
\left(\frac{q^2(q^2-3)}2,\ q^2,\ 4,\ 2(q^2-3),\ q^2-3,\ 4\right).
\]
Moreover, $r-\lambda_1=q^2-3>0$ and $
rk-v\lambda_2=4(q^2-6)>0,$
so the design is regular group-divisible. Corollary~\ref{cor:min_distance_rho} establishes that the underlying code has minimum distance two.
\end{IEEEproof}

\section{Numerical Examples}
This section gives numerical examples illustrating the preceding theorems. For each array-based QC-LDPC code, supports of the prescribed weight are taken as blocks and the parameters $(b,v,k,r,\lambda_1,\lambda_2)$ are evaluated. The entries are evaluations of the proved formulas, rather than a separate claim of exhaustive codeword enumeration.
\begin{table}[htbp]
    \centering
    \caption{Numerical Examples of the $PBIBD(2)$ Parameters for $H_{(0,1,2)}(q)$}
    \label{tab:H012}
    \setlength{\tabcolsep}{8pt}
    \renewcommand{\arraystretch}{1.1}
    \begin{tabular}{cccccccc}
        \toprule
        $q$ & $d$ & $b$ & $v$ & $k$ & $r$ & $\lambda_1$ & $\lambda_2$ \\
        \midrule
        3  & 6 & 3     & 9   & 6 & 2   & 1  & 2 \\
        5  & 6 & 50    & 25  & 6 & 12  & 3  & 2 \\
        7  & 6 & 245   & 49  & 6 & 30  & 5  & 2 \\
        9  & 6 & 756   & 81  & 6 & 56  & 7  & 2 \\
        11 & 6 & 1815  & 121 & 6 & 90  & 9  & 2 \\
        13 & 6 & 3718  & 169 & 6 & 132 & 11 & 2 \\
        15 & 6 & 6825  & 225 & 6 & 182 & 13 & 2 \\
        17 & 6 & 11560 & 289 & 6 & 240 & 15 & 2 \\
        19 & 6 & 18411 & 361 & 6 & 306 & 17 & 2 \\
        21 & 6 & 27930 & 441 & 6 & 380 & 19 & 2 \\
        \bottomrule
    \end{tabular}
\end{table}

The values $q=9,15,21$ in Table~\ref{tab:H012} are composite. Nevertheless, the corresponding codes have $d=6$ and the PBIBD(2) parameters agree with Theorem~\ref{thm:pbiBD_structure1}. These entries illustrate the composite orders covered by the theorem.
\begin{table}[htbp]
    \centering
    \caption{Numerical Examples of the $PBIBD(2)$ Parameters for
    $H_{(1,4,7)}(q)$}
    \label{tab:numerical_H012_H147}
    \setlength{\tabcolsep}{4pt}
    \renewcommand{\arraystretch}{1.1}
    \begin{tabular}{cccccccc}
        \toprule
        $q$ & $d$ & $b$ & $v$ & $k$ & $r$ & $\lambda_1$ & $\lambda_2$ \\
        \midrule
        3 & 2 & 27    & 9   & 4 & 12  & 6   & 4 \\
         9 & 2 & 3159    & 81   & 4 & 156  & 78   & 4 \\
        15 & 2 & 24975   & 225  & 4 & 444  & 222  & 4 \\
        21 & 2 & 96579   & 441  & 4 & 876  & 438  & 4 \\
        27 & 2 & 264627  & 729  & 4 & 1452 & 726  & 4 \\
        33 & 2 & 591327  & 1089 & 4 & 2172 & 1086 & 4 \\
        39 & 2 & 1154439 & 1521 & 4 & 3036 & 1518 & 4 \\
        45 & 2 & 2047275 & 2025 & 4 & 4044 & 2022 & 4 \\
        51 & 2 & 3378699 & 2601 & 4 & 5196 & 2598 & 4 \\
        \bottomrule
    \end{tabular}
\end{table}

For $H_{(1,4,7)}(q)$, every $q$ in Table~\ref{tab:numerical_H012_H147} satisfies $q\equiv3\pmod6$, and the entries with $q\ge9$ instantiate Theorem~\ref{thm:weight4_pbibd_q3mod6}. The additional small case $q=3$ follows directly from Lemmas~\ref{lemma:two_rho_set_matching} and~\ref{lemma:rho_param_calc}. Moreover, $r-\lambda_1>0$ and $rk-v\lambda_2>0$ in every case, numerically confirming that the designs are regular group-divisible PBIBD(2)s.
\begin{table}[htbp]
    \centering
    \caption{Numerical Examples of the $PBIBD(2)$ Parameters for $H_{(0,1)}(q)$~(1)}
    \label{tab:H01_numerical_1}
    \setlength{\tabcolsep}{8pt}
    \renewcommand{\arraystretch}{1.1}
    \begin{tabular}{cccccccc}
        \toprule
        $q$ & $d$ & $b$ & $v$ & $k$ & $r$ & $\lambda_1$ & $\lambda_2$ \\
        \midrule
        3  & 4 & 9      & 9   & 4 & 4     & 2    & 1 \\
        4  & 4 & 36     & 16  & 4 & 9     & 3    & 1 \\
        5  & 4 & 100    & 25  & 4 & 16    & 4    & 1 \\
        6  & 4 & 225    & 36  & 4 & 25    & 5    & 1 \\
        7  & 4 & 441    & 49  & 4 & 36    & 6    & 1 \\
        8  & 4 & 784    & 64  & 4 & 49    & 7    & 1 \\
        9  & 4 & 1296   & 81  & 4 & 64    & 8    & 1 \\
        10 & 4 & 2025   & 100 & 4 & 81    & 9    & 1 \\
        11 & 4 & 3025   & 121 & 4 & 100   & 10   & 1 \\
        12 & 4 & 4356   & 144 & 4 & 121   & 11   & 1 \\
        \bottomrule
    \end{tabular}
\end{table}
\begin{table}[htbp]
    \centering
    \caption{Numerical Examples of the $PBIBD(2)$ Parameters for $H_{(0,1)}(q)$~(2)}
    \label{tab:H01_numerical_2}
    \setlength{\tabcolsep}{8pt}
    \renewcommand{\arraystretch}{1.1}
    \begin{tabular}{cccccccc}
        \toprule
        $q$ & $d$ & $b$ & $v$ & $k$ & $r$ & $\lambda_1$ & $\lambda_2$ \\
        \midrule
        3  & 4 & 6      & 9   & 6 & 4     & 2    & 3 \\
        4  & 4 & 96     & 16  & 6 & 36    & 12   & 12 \\
        5  & 4 & 600    & 25  & 6 & 144   & 36   & 27 \\
        6  & 4 & 2400   & 36  & 6 & 400   & 80   & 48 \\
        7  & 4 & 7350   & 49  & 6 & 900   & 150  & 75 \\
        8  & 4 & 18816  & 64  & 6 & 1764  & 252  & 108 \\
        9  & 4 & 42336  & 81  & 6 & 3136  & 392  & 147 \\
        10 & 4 & 86400  & 100 & 6 & 5184  & 576  & 192 \\
        11 & 4 & 163350 & 121 & 6 & 8100  & 810  & 243 \\
        12 & 4 & 290400 & 144 & 6 & 12100 & 1100 & 300 \\
        \bottomrule
    \end{tabular}
\end{table}

For $H_{(0,1)}(q)$, Tables~\ref{tab:H01_numerical_1} and~\ref{tab:H01_numerical_2} contain both odd and even values of $q$. The PBIBD(2) parameters obtained from weight-four and weight-six supports agree with Theorems~\ref{thm:pbiBD_structure2} and~\ref{thm:pbiBD_structure3}, respectively, illustrating both parity cases in the stated range $q\ge3$.

\section{Conclusion and Outlook}

Starting from the parity-check structure of array-based QC-LDPC codes, we analyzed the block-row pairing relations among columns in low-weight codeword supports and identified the induced combinatorial structures. For three forms of array-based QC-LDPC codes, the support systems yield PBIBD(2)s based on $L_2(q)$, $L_3(q)$, and group-divisible two-class association schemes. These results show that block-row pairings provide an effective description of the combinatorial properties of low-weight supports and a direct route from array-based QC-LDPC codes to partially balanced designs.

This paper has focused on arrays of circulant permutation matrices. A natural extension is to replace those blocks by other algebraically structured matrices, such as companion matrices, and determine whether their low-weight supports still induce association schemes and PBIBDs. It is also worth asking whether suitable parameter choices lead to support systems of higher-strength $t$-designs. A further coding-theoretic direction is to reuse the PBIBDs constructed here as parity-check structures and study the rank, girth, minimum distance, and iterative-decoding behavior of the resulting codes.

\section*{Acknowledgement}
This research is supported by the China Postdoctoral Science Foundation under Grant No. 2025M783088, the Natural Science Foundation of Guangdong Province under Grant Nos. 2025A1515110267, 2026A1515012796, 2026A1515012543,  the National Key Research and Development Program of China under Grant Nos. 2021YFA1000602, 2021YFA1000603, 2025YFA1017200, and the National Natural Science Foundation of China under Grant Nos. 126011027, 12571572, 12501728,  62401144.

\end{document}